\documentclass[
notitlepage,
floatfix,
aps,pra,
reprint,
twocolumn,
superscriptaddress,
longbibliography
]{revtex4-2}

\usepackage{tikz}
\usetikzlibrary{quantikz}
\usepackage{braket}
 
\usepackage[lmargin=.7in,rmargin=.7in,tmargin=.7in,bmargin=1in]{geometry}
\usepackage{amsmath,amssymb,amsfonts,enumitem}
\usepackage{amsthm}
 
\usepackage{graphicx}
\usepackage{textcomp}
\usepackage[dvipsnames]{xcolor}
\usepackage{mathtools}
\usepackage{subfigure}
\usepackage{bm}
\usepackage{times}
\usepackage{algorithm}
\usepackage{algpseudocode}
\usepackage{subfiles}
\usepackage{xcolor}
\usepackage{soul}
\setstcolor{purple}

\usepackage{minted}
 
\setminted[python]{
fontsize = \footnotesize,
}

\usepackage{pifont}
\newcommand{\Tr}{\text{Tr}}

\renewcommand{\Re}{\operatorname{Re}}

\usepackage[normalem]{ulem}
\usepackage[colorlinks,linkcolor=blue,
    citecolor=blue,
    urlcolor=blue]{hyperref}
\usepackage{graphicx}
\usepackage{tikz}
\newcommand{\Var}{V_{\Psi}}

\usepackage{tabularray} 
\usepackage[dvipsnames]{xcolor}

\DeclarePairedDelimiterX\ketbra[2]{\lvert}{\rvert}{#1\delimsize\rangle\!\delimsize\langle#2}%
\DeclarePairedDelimiterX\projector[1]{\lvert}{\rvert}{#1\delimsize\rangle\!\delimsize\langle#1}

\newtheorem{theorem}{Theorem}  

\newtheorem{proposition}[theorem]{Proposition}
\newtheorem{lemma}[theorem]{Lemma}

\def\r{r}

\usepackage{minitoc}
\usepackage[subfigure]{tocloft}
\renewcommand \partname{}
\begin{document}

\nocite{REVTEX42Control,apsrev42Control}

\title{
Tailoring polynomial filters for ground-state energy estimation guided by Riemannian geometry
}
\newcommand{\EPFL}{Institute of Physics, École Polytechnique Fédérale de
Lausanne (EPFL), Lausanne, Switzerland}
\newcommand{\KEIO}{Quantum Computing Center, Keio University, Hiyoshi 3-14-1, Kohoku-ku, Yokohama 223-8522, Japan}
\author{Yudai Suzuki}

\affiliation{\EPFL}\affiliation{\KEIO}
\newcommand\FOKUS{Fraunhofer Institute FOKUS, Berlin, Germany}
\author{René Zander} 
\affiliation{\FOKUS}

\author{Andrew Wright}
\affiliation{\EPFL}
\affiliation{Nanyang Quantum Hub, School of Physical and Mathematical Sciences, Nanyang Technological University, 637371, Singapore}
\author{Li Xiaoyue}
\affiliation{Nanyang Quantum Hub, School of Physical and Mathematical Sciences, Nanyang Technological University, 637371, Singapore}
\author{Thais L. Silva}
\affiliation{Quantum Research Center, Technology Innovation Institute, Abu Dhabi, UAE}
\author{Trong Duong}
\affiliation{Chair for Computational Analysis of Technical Systems, RWTH Aachen University, Aachen, Germany}
\author{Oriel Kiss}
\affiliation{IQM Quantum Computers, Georg-Brauchle-Ring 23-25, 80992 Munich, Germany}

\author{Matic Petri\v{c}} 
\affiliation{\FOKUS}

\author{Nelly H. Y. Ng }
\affiliation{Nanyang Quantum Hub, School of Physical and Mathematical Sciences, Nanyang Technological University, 637371, Singapore}
\affiliation{Centre for Quantum Technologies, Nanyang Technological University, 50 Nanyang Avenue 639798, Singapore}

\author{Marek Gluza}
\email{marekludwik.gluza@ntu.edu.sg}
\affiliation{Nanyang Quantum Hub, School of Physical and Mathematical Sciences, Nanyang Technological University, 637371, Singapore}

\begin{abstract}

Constructing polynomial eigenvalue filters of Hamiltonians offers a versatile approach to quantum algorithm design with a wide range of applications to computational tasks. 
In this work, we propose a method for tailoring polynomial filters based on geodesic gradient descent, i.e., gradient descent on a Riemannian manifold, with a particular focus on ground-state energy estimation.
The key idea of our approach builds on a connection between geodesic gradient descent on the special unitary group and polynomial filter synthesis: the choice of step sizes in geodesic gradient descent determines the coefficients of the corresponding polynomial.
To exploit this connection, we derive analytical expressions for the one-step optimal line search (OLS) in geodesic gradient descent.
We then develop two strategies for polynomial filter synthesis based on these expressions.
The first is \textit{greedy OLS} (GOLS), which applies the OLS at each step.
The second is \textit{root-adapted greedy OLS} (RAGOLS), a heuristic that adaptively updates the roots of the filter polynomial using the OLS in pursuit of global optimality.
We numerically demonstrate that, in the presence of measurement shot noise, RAGOLS can outperform the Krylov subspace method at the same cost of quantum circuit executions.
Moreover, through matrix product state simulations of the XXZ model on an $8\times 8$ square lattice, we investigate the usefulness of OLS for larger system sizes.
These results highlight the potential of geodesic gradient descent as a foundation for constructing polynomial energy filters.

\end{abstract}
\date{\today}
\maketitle

\doparttoc 
\faketableofcontents 
\part{}

\section{Introduction}
Polynomial transformations of operators are a fundamental ingredient in the design of quantum algorithms~\cite{martyn2021grand,gilyen2019quantum,PRXQuantum.5.020368}. 
For instance, quantum linear system solvers rely on polynomial approximations to the inverse function~\cite{morales2026,harrow2009quantum,childs2017quantum,lin2020optimal}, while approximations to the exponential function can be used for Hamiltonian simulation~\cite{low2017optimal,low2019hamiltonian}. 
These examples highlight the importance of efficiently constructing polynomial transformations tailored to the computational task.

Polynomial filtering is also a promising approach to ground-state energy estimation, which has broad relevance to quantum physics and quantum chemistry~\cite{alexeev2024quantum,mcardle2020quantum}. 
Although finding the ground state of a general Hamiltonian is QMA-hard~\cite{GottesmanQMA,Kempe-SIAM-2006,Bausch,Kempe-QIC-2003}, quantum algorithms can exploit structures in many physically relevant instances to achieve potential advantages over classical approaches. 
One example is a polynomial approximation to the sign function that can be used to retain the ground-state component of an initial state, while suppressing contributions from excited states. 
Such filtering techniques have been used to develop advanced quantum algorithms~\cite{ge2019faster,lin2020optimal,dong2022ground}.

Another major approach to ground-state energy estimation is to exploit physically motivated dynamics, most notably imaginary-time evolution~\cite{GellmannLow}. 
As a thermodynamic-like process, imaginary-time evolution filters out higher-energy components of an initial state and converges toward the ground state, provided that the initial state has nonzero overlap with the ground state~\cite{chan2023simulating,sze2025hamiltonian}.
Indeed, this approach connects to a broader range of areas.
On the one hand, the evolution is closely related to polynomial filtering~\cite{fragmented_QITE2024}, since the corresponding exponential operator can be approximated by polynomials over a bounded spectral interval. 
On the other hand, recent studies~\cite{gluza_DB_QITE_2024,mcmahon2025equatingquantumimaginarytime} have revealed the equivalence between imaginary-time evolution and geodesic gradient descent (i.e., Riemannian optimization)~\cite{boumal2020introduction,helmke2012optimization, absil2008optimization,sato2021riemannian,fong2022population}; in particular, the evolution can be viewed as a steepest-descent trajectory that minimizes the energy over a manifold of unitary operators. 
These links thus suggest that geodesic gradient descent may provide a geometric approach to polynomial filtering in ground-state search.

In this work, we exploit geodesic gradient descent to develop a method for tailoring polynomial filters. 
Our key observation is that the geodesic gradient descent itself provides a dynamical procedure for constructing polynomial filters.
More concretely, for a state $\ket{\Psi}$, a geodesic gradient descent update generated by the commutator of the Hamiltonian and the state projector can be expressed as a linear polynomial filter~\cite{suzuki2025double}:
\begin{align}
    e^{s[|\Psi\rangle\langle\Psi|,H]}\ket{\Psi}=\frac{(H-\r_sI)\ket\Psi}{\|(H-\r_s I)\ket\Psi\|}\ ,\ \label{eq geodesic update qsp correspondence}
\end{align}
up to a global phase. Here $s$ denotes the length of the update along the geodesic in the  gradient direction, and $\r_s$ is the root of the linear polynomial. 
This suggests that the step sizes in geodesic gradient descent are directly linked to the coefficients of the polynomial transformations generated by the dynamics.

To utilize this connection, we derive a closed-form expression for the one-step optimal line search (OLS) in geodesic gradient descent for energy minimization.
The OLS determines the step size $s$ that yields the maximum energy reduction in a single update. Through the correspondence in Eq.~\eqref{eq geodesic update qsp correspondence}, this optimal step size also specifies the root $\r_s$ of the associated linear filter polynomial. 
This provides a direct means of incorporating local energy-minimization dynamics into polynomial filter construction.

Building on this result, we propose two strategies for constructing polynomial filters for ground-state energy estimation. 
The first, greedy OLS (GOLS), applies the one-step OLS at each iteration to construct a polynomial filter with a prescribed degree. 
Although each update is locally optimal, the resulting polynomial is not necessarily globally optimal; that is, it may not be the optimal polynomial of the same degree. 
To address this limitation, we introduce root-adapted greedy OLS (RAGOLS), a heuristic strategy that uses the OLS to adaptively update the roots of the filter polynomial in pursuit of global optimality.
We numerically observe that the roots obtained from RAGOLS are close in value to those of the polynomial arising from Krylov subspace methods~\cite{saad2011numerical,saad2003iterative,lanczos1950iteration,arnoldi1951principle}.

We also numerically evaluate the performance of the proposed methods.
In the presence of finite measurement-shot noise, our numerical results demonstrate that the proposed approach can yield more accurate ground-state energy estimates than the Krylov subspace method, using the same budget of quantum circuit executions.
For the numerical implementation, we provide a full compilation in Qrisp of quantum circuits involving block-encoding to estimate the Hamiltonian moments required by both methods~\cite{seidel2024qrisp,petric2026blockencodings}. 
These results indicate the applicability of our methods for near-term quantum applications. 
As an outlook for large-scale quantum computations, we simulate the XXZ model on an $8\times 8$ square lattice using matrix-product states and find that polynomial filters constructed using GOLS outperform non-adaptive polynomial filters.
This also highlights the potential benefit of incorporating OLS information into polynomial filter construction.

The core of our framework is the concrete connection between geodesic gradient descent and polynomial filter synthesis, which enables geometric optimization dynamics to guide the systematic construction of polynomial filters. 
Such a connection highlights the value of geometric optimization for tailoring polynomial filters.
More broadly, our results connect several distinct approaches, including quantum signal processing (QSP)~\cite{martyn2021grand,gilyen2019quantum,PRXQuantum.5.020368}, imaginary-time evolution, Riemannian optimization, and Krylov subspace methods. 
This perspective may provide a foundation for developing more general algorithms for eigenvalue estimation and quantum simulation.

\section{Framework}
In this section, we review geodesic gradient descent, a steepest-descent algorithm on the Riemannian manifold of unitary operators, in the context of ground-state preparation and ground-state energy estimation. We then establish the connection between geodesic gradient descent and polynomial filter synthesis by showing how its dynamical evolution can be viewed as a procedure for building polynomial functions. Finally, we introduce the Krylov subspace method to show how the method can also be understood from the perspective of polynomial filters.

\subsection{Geodesic gradient descent}
\label{sec:ggu_overview}

Geodesic gradient descent is an approach to solving optimization problems by following the steepest descent direction on a Riemannian manifold, rather than in flat Euclidean space.
Here, we provide a pedagogical overview of geodesic gradient descent in the context of ground-state preparation and ground-state energy estimation.

Let us first recall the ground-state preparation and ground-state energy estimation problems. Consider a Hamiltonian $H=\sum_{k=0}^{N-1}\lambda_{k}\ket{\lambda_{k}}\bra{\lambda_{k}}$ acting on an $N$-dimensional Hilbert space.
For simplicity, we assume that its eigenvalues are nondegenerate, $\lambda_{0}<\ldots <\lambda_{N-1}$, and denote the corresponding eigenvectors by $\{\ket{\lambda_{k}}\}$.
Then, ground-state preparation aims to prepare the ground state, i.e., lowest-energy eigenstate, $\ket{\lambda_0}$, whereas ground-state energy estimation seeks its corresponding eigenvalue $\lambda_{0}$.

We formulate both tasks as optimization problems on a Riemannian manifold, with the mean energy serving as the objective function. 
To this end, we first specify the optimization manifold and the corresponding cost function, and then derive the geodesic gradient descent update.

\medskip
\paragraph*{Optimization manifold.---}For the manifold, since the optimization concerns quantum states, we can naturally consider two choices.
The first is the complex projective manifold $\mathbb{CP}^{N-1}$, which represents the space of pure quantum states up to a global phase~\cite{anandan1990geometry,bengtsson2017geometry,mukunda1993quantum}.
The second is the special unitary group, $\mathrm{SU}(N)=\left\{U\in\mathbb{C}^{N\times N}| U^{\dagger} U=I,\ \det U=1\right\}$, whose elements represent unitary transformations that describe quantum gates in quantum computing.
Indeed, these two manifolds are closely related. 
Specifically, for any fixed normalized reference state $\ket{\Psi_0}$, the action of $\mathrm{SU}(N)$ generates all pure states up to a global phase:
\begin{equation}
    \mathbb{CP}^{N-1} \cong \left\{U\ket{\Psi_0}|U\in\mathrm{SU}(N)\right\}_{\sim}\ ,
\end{equation}
where $\sim$ denotes the equivalence relation $\ket{\Phi}\sim \ket\Omega \Leftrightarrow \ket \Phi = e^{i\phi}\ket\Omega$ for some $\phi\in[0,2\pi)$. 
Hence, we consider $\mathrm{SU}(N)$ as the optimization manifold throughout this work.

\medskip
\paragraph*{Energy cost function.---}We next introduce the cost function, which quantifies the quality of a candidate state generated by a unitary transformation $U$ of some reference state $\ket{\Psi_0}$, namely, $\ket{\Psi}=U\ket{\Psi_0}$. 
Specifically, we consider its mean energy with respect to the problem Hamiltonian $H$,
\begin{align} \label{eq:cost_1}
    C(U)=\bra{\Psi}H\ket{\Psi}= \bra{\Psi_0}U^{\dagger}HU\ket{\Psi_0} \ ,
\end{align}
as a cost function.
By the variational principle, this cost function is bounded below by the ground-state energy $\lambda_0$, with equality attained if and only if $\ket{\Psi}$ is the ground state. Thus, both tasks can be formulated as minimizing the mean energy.

\medskip
\paragraph*{Geodesic gradient descent for ground-state search.---}
Given the optimization manifold and the cost function, we now formulate geodesic gradient descent, i.e., a steepest-descent method on the manifold. 
The key to deriving the steepest-descent direction is to identify the Riemannian gradient, which is characterized by two conditions~\cite{helmke2012optimization,riemannianflowPhysRevA.107.062421,schulte2010gradient}: the tangency condition and the compatibility condition. 
In essence, the tangency condition requires the gradient to belong to the tangent space at a given point in the manifold, whereas the compatibility condition relates the gradient to the directional derivative through the Riemannian metric.

We now work through this construction in our setting.
We first equip $\mathrm{SU}(N)$ with the bi-invariant Riemannian metric induced by the Hilbert–Schmidt inner product $g_U(A,B)=\Re{\Tr(A^\dagger B)}$, where $A,B\in T_U\mathrm{SU}(N)$ are elements of the tangent space at $U \in \mathrm{SU}(N)$. 
Note that the tangent space at the identity coincides with the Lie algebra
$ \mathfrak{su}(N) = \left\{ W\in\mathbb C^{N\times N} \,\middle|\, W^\dagger=-W,\ \Tr(W)=0 \right\}$.
More generally, the tangent space at $U\in\mathrm{SU}(N)$ can be expressed as
$T_U\mathrm{SU}(N) = \left\{WU\,\middle|\,W\in\mathfrak{su}(N)\right\}$.
With this metric, the geodesic starting at $U$ with initial tangent vector $WU$ is given by $U(s)=e^{sW}U$ for $s\in\mathbb{R}$.

The compatibility condition requires that the inner product of the gradient with any tangent vector $WU\in T_U\mathrm{SU}(N)$, defined by the above metric, equals the directional derivative of the cost function along that vector, $\mathrm{D}C_{U}[WU]$.
Namely, the Riemannian gradient satisfies
\begin{equation}\label{eq:compatibility}
    g_{U}(\mathrm{grad}_{U}C, WU) =\mathrm{D}C_{U}[WU]\ .
\end{equation}
This means that the inner product of the gradient with any tangent vector must reproduce the directional derivative of the cost function along that vector. To identify the gradient, we therefore calculate this directional derivative. 
For a tangent direction $WU$, where $W\in\mathfrak{su}(N)$, we consider the curve $U(s)=e^{sW}U$.
Denoting $\ket{\Psi}=U\ket{\Psi_0}$, we obtain
\begin{align}
    \mathrm{D}C_{U}[WU] &= \lim_{s\rightarrow 0} \frac{C(e^{sW}U) - C(U)}{s}\\\nonumber 
    &= \bra{\Psi}[H,W]\ket{\Psi}\ .
\end{align}
Using the cyclicity of the trace, this reads
\begin{align}
    \mathrm{D}C_{U}[WU]  =\Tr\left( [\ketbra{\Psi}{\Psi},H]\, W\right) = g_{U}(-[\ketbra{\Psi}{\Psi},H]U, WU) \ .
    \label{eq directional derivative g}
\end{align}
Comparing this expression with Eq.~\eqref{eq:compatibility}, we identify the Riemannian gradient as
\begin{align}
    \mathrm{grad}_{U}\ C = -[\ketbra{\Psi}{\Psi}, H]U \ .
\end{align}
Accordingly, evolving the initial state $\ket{\Psi}$ along the geodesic by the negative Riemannian gradient, $-\mathrm{grad}_{U}\ C$, yields
\begin{align}
    \ket{\Psi(s)}
    =e^{s\left[\ketbra{\Psi}{\Psi}, H\right]}\ket{\Psi}\ .
    \label{eq:gradient_update}
\end{align}
We refer to Eq.~\eqref{eq:gradient_update} as the geodesic gradient descent update.
The parameter $s$ has similar meaning to fixing the learning rate in ordinary gradient descent.

\subsection{Connection between geodesic gradient descent and polynomial filters}

We now establish the connection between the geodesic gradient descent update in Eq.~\eqref{eq:gradient_update} and polynomial filter synthesis. More specifically, we show that each geodesic gradient descent update can be expressed exactly as the action of a normalized linear polynomial of the Hamiltonian $H$ on the current state. Consequently, the update provides a dynamical procedure for constructing polynomial filters.

As shown in Eq.~\eqref{eq geodesic update qsp correspondence}, 
the key observation is that the geodesic gradient descent update is mathematically equivalent to applying a linear polynomial in $H$. 
This equivalence is clarified by the following lemma.

\begin{lemma}[QSP implementation of the gradient-geodesic update~\cite{suzuki2025double}]
\label{prop:RGD_linear_polynomial}
Let $\Psi=\ketbra{\Psi}{\Psi}$ be a pure state and $H$ a Hamiltonian.
We define the mean energy and the energy variance as $E_{\Psi}=\braket{\Psi|H|\Psi}$ and $V_{\Psi}=\braket{\Psi|H^2|\Psi}-E_{\Psi}^2$, respectively.
For $V_\Psi\neq 0$ and any $s\in \mathbb R$, we obtain
    \begin{align}\label{eq:s-step}
        \ket{\Psi(s)}=e^{s[\Psi,H]}\ket\Psi=\big(a(s)\,I+b(s)\,H\big)\ket\Psi \ ,
    \end{align}
   with
    \begin{align}
        a(s)&=\cos(s\sqrt{\Var})+\frac{E_\Psi\sin(s\sqrt{\Var})}{\sqrt{\Var}}\ ,
        \label{eq:a(s)}\\
        b(s)&=-\frac{\sin(s\sqrt{\Var})}{\sqrt{\Var}}\ .
        \label{eq:b(s)}
    \end{align}
\end{lemma}
Lemma~\ref{prop:RGD_linear_polynomial} enables us to express the geodesic gradient descent update as a normalized linear polynomial in $H$.
By choosing $s$ such that $a(s)=-\r/\|(H-\r I)\ket{\Psi}\|$ and $b(s)=1/\|(H-\r I)\ket{\Psi}\|$, we obtain Eq.~\eqref{eq geodesic update qsp correspondence} up to an overall sign. 
Concretely, when $\sin(s\sqrt{V_\Psi})\neq 0$, the step size $s$ and the corresponding polynomial root $\r$ are related by
\begin{align}
    \r_s &= \frac{E_\Psi\sin(s\sqrt{\Var}) + \sqrt{\Var}\cos(s\sqrt{\Var})}{\sin(s\sqrt{\Var})}\ 
    \nonumber  \\
    &= E_\Psi + \sqrt{V_\Psi} \cot{(s\sqrt{V_\Psi})} \label{eq s to tau}\ , \\
     s_\r&=\frac{1} {\sqrt{V_\Psi}}\arctan\left(\frac{\sqrt{V_\Psi}}{ \r - E_\Psi}\right)\ .
    \label{eq tau to s}
\end{align}

We emphasize that this correspondence is exact, not an approximation based on a first-order Taylor expansion. The proof below makes this explicit by showing how the powers of the commutator, when acting on the state, give rise to a form of linear polynomials.
\begin{proof}
    By definition, $e^{sW_H}=\sum_{k=0}^\infty \frac{s^k}{k!}W_H^k$, where $W_H=[\Psi, H]$.
    When acting on $\ket \Psi$, the first two powers are given by 
    \begin{align}
        W_H\ket\Psi&=-(H-E_\Psi I)\ket \Psi \ ,
        \label{eq:W_H_first}\\
        W_H^2\ket\Psi&=-(\bra\Psi H^2\ket\Psi-E_\Psi^2)\ket\Psi=-\Var\ket\Psi\ .
        \label{eq:W_H_second}
    \end{align}
    It follows that $W_H^{2k}\ket{\Psi}=(-\Var)^{k}\ket{\Psi}$ and $W_H^{2k+1}\ket{\Psi}=-(-\Var)^{k}(H-E_{\Psi}I)\ket{\Psi}$. 
    Consequently, substituting these expressions into the power series yields
    \begin{align}
        e^{sW_H}\ket\Psi=&\sum_{k=0}^\infty (-1)^k \frac{(s\sqrt \Var)^{2k}}{(2k)!}\ket\Psi\\
        \ \ &-\sum_{k=0}^\infty(-1)^{k}\frac{(s\sqrt\Var)^{2k+1}}{\sqrt\Var(2k+1)!}(H-E_\Psi)\ket\Psi\nonumber\\
        =&\bigg[\cos(s\sqrt{\Var})+\frac{E_{\Psi}\sin(s\sqrt{\Var})}{\sqrt{\Var}}\bigg]\ket\Psi\\
        &-\frac{\sin(s\sqrt{\Var})}{\sqrt{\Var}}H\ket\Psi\nonumber\\
        =& \big(a(s)I+b(s)H\big)\ket\Psi\ .
    \end{align}
\end{proof}

Lemma~\ref{prop:RGD_linear_polynomial} reveals that a sequence of geodesic gradient descent updates results in a product of linear polynomials in $H$. More explicitly, after $K$ successive updates, the resulting state can be written as
\begin{equation}
     \prod_{k=0}^{K-1} e^{s_{k}[\Psi_{k},H]}\ket{\Psi_{0}}=\frac{\prod_{k=0}^{K-1}(H-\r_{k} I)\ket{\Psi_0}}{\|\prod_{k=0}^{K-1}(H-\r_{k} I)\ket{\Psi_0}\|}\ , \label{eq:poly_ggdu}
\end{equation}
where $\r_k$ is the root associated with the $k$-th update.
We note that this construction directly yields polynomials with real roots, and complex roots cannot be realized through the update in Eq.~\eqref{eq:gradient_update} alone.
Ref.~\cite{suzuki2025double} shows that this restriction can be overcome by introducing reflection operators of the form $e^{i\theta \Psi_{k}}$, where $\theta\in [0,2\pi)$ and $\Psi_{k}=\ket{\Psi_{k}}\bra{\Psi_{k}}$ for $k=0,\ldots,K-1$.
This allows us to generalize the construction from real-root polynomials in Eq.~\eqref{eq:poly_ggdu} to polynomials with complex roots~\cite{suzuki2025double}.

\subsection{Krylov subspace methods} \label{sec:KSM}

We next describe a seemingly underappreciated yet direct connection between polynomial filters and the Krylov subspace methods~\cite{saad2011numerical,saad2003iterative,lanczos1950iteration,arnoldi1951principle}. 
This connection is relevant both to our proposed methods and to the numerical comparisons presented later in this manuscript.

Krylov subspace methods provide an approach to estimating extremal eigenvalues of a Hermitian operator. 
More specifically, for ground-state energy estimation, the goal is to minimize the Rayleigh quotient defined as
\begin{equation}
    E_{\psi} = \frac{\bra\psi H\ket\psi}{\bra\psi\psi\rangle}\ , \label{eq:Rayleigh}
\end{equation}
where $H$ is a target Hamiltonian and $\ket{\psi}$ is a nonzero state that need not be normalized. 
To this end, the method introduces the Krylov subspace 
\begin{align}
&\mathcal{K}_{K+1}(H, \ket{\Psi_0}) \nonumber \\ 
&\quad =\mathrm{span}\{\ket{\Psi_0}, H\ket{\Psi_0}, H^2\ket{\Psi_0},\dots, H^{K}\ket{\Psi_0}\}\ 
\end{align}
generated by an initial pure state $\ket{\Psi_0}$.
Then, this approach seeks to minimize the Rayleigh quotient over this subspace, yielding the approximation $\lambda_{\min}^{K}= \min_{\ket\psi\in\mathcal K_{K+1}\setminus\{0\}}E_{\psi}$.
In other words, the key idea of the method is to restrict the search to states spanned by successive powers of the Hamiltonian acting on the initial state, rather than searching over the entire Hilbert space.

We now make this minimization more explicit by expressing it in the Krylov basis.
Let
\begin{equation}
    \ket{\phi_j}=H^j\ket{\Psi_0},\qquad j=0,\ldots,K\ ,
\end{equation}
denote the basis vectors.
An arbitrary state in the Krylov subspace can then be written as 
\begin{equation} \label{eq:state_in_KS}
    \ket{\psi}=\sum_{j=0}^{K}a_j\ket{\phi_j}\ .
\end{equation}
In terms of the coefficient vector $\mathbf{a}=(a_0, \dots, a_{K})^T$, the Rayleigh quotient for a state $\ket{\psi}\in \mathcal{K}_{K+1}(H, \ket{\Psi_0})$ can be expressed as
\begin{equation} \label{eq:Rayleigh_quo_k}
    E(\mathbf{a})=\frac{\mathbf{a}^\dagger\mathbf{H}\mathbf{a}}{\mathbf{a}^\dagger\mathbf{S}\mathbf{a}} \ ,
\end{equation}
where we define $E(\mathbf{a})$ to emphasize that the minimization is now over the coefficients $\mathbf{a}$. 
Here, $\mathbf{S}$ and $\mathbf{H}$ are, respectively, the overlap matrix and the projected Hamiltonian matrix, defined by
\begin{align}
    \textbf{S}_{ij}=\bra{\phi_i}\phi_j\rangle=\bra{\Psi_0}H^{i+j}\ket{\Psi_0}\ , \label{eq:S_mat}
\end{align}
and
\begin{align}
    \textbf{H}_{ij}=\bra{\phi_i}H\ket{\phi_j}=\bra{\Psi_0}H^{i+j+1}\ket{\Psi_0}  \label{eq:H_mat}
\end{align}
for $i,j=0,\dots,K$.

The minimization of $E(\mathbf{a})$ can now be recast as a generalized eigenvalue problem:
\begin{align}
    \textbf{H}\mathbf{a}\ =\lambda \textbf{S}\mathbf{a}\ .
\label{eq generalized eigenvalue}\end{align}
To obtain this correspondence, we consider the stationary points of the Rayleigh quotient under the normalization constraint $\mathbf{a}^\dagger\mathbf{S}\mathbf{a}=1$.
Introducing the Lagrangian $ \mathcal L(\mathbf{a},\lambda)=\mathbf{a}^\dagger \textbf{H}\mathbf{a}-\lambda(\mathbf{a}^\dagger\textbf{S}\mathbf{a}-1)$, the stationarity condition with respect to $\mathbf{a}^\dagger$ gives 
\begin{equation}
    \frac{\partial\mathcal L}{\partial \mathbf{a}^{\dagger}}=\textbf{H}\mathbf{a}-\lambda \textbf{S}\mathbf{a}=0\ ,
\end{equation}
which is precisely the generalized eigenvalue problem in Eq.~\eqref{eq generalized eigenvalue}.
The corresponding generalized eigenvalues are the stationary values of the Rayleigh quotient, and its smallest eigenvalue therefore gives the minimum in Eq.~\eqref{eq:Rayleigh_quo_k}.

Importantly, the generalized eigenvalue problem can also be interpreted as an optimization over polynomial functions. Recall that an arbitrary state in the Krylov subspace, as given in Eq.~\eqref{eq:state_in_KS}, can be expressed as
\begin{equation}
    \ket{\psi}=\sum_{j=0}^{K}a_jH^{j}\ket{\Psi_{0}}=P_{a}(H) \ket{\Psi_{0}}\ ,
\end{equation}
where $P_{a}(H):= \sum_{j=0}^{K}a_jH^{j}$ is a polynomial in $H$ of degree at most $K$, with coefficients specified by the vector $a$. 
Consequently, solving the generalized eigenvalue problem in Eq.~\eqref{eq generalized eigenvalue}  is equivalent to finding the polynomial coefficients that optimize the Rayleigh quotient within the space of polynomials of degree at most $K$.

Although this polynomial representation follows directly from the definition of the Krylov subspace, it offers a useful perspective on Krylov subspace methods in the context of quantum algorithms. 
Rather than viewing these methods solely as approaches to eigenvalue estimation based on subspace diagonalization, we can also interpret them as procedures for constructing an optimal polynomial filter.
In this picture, the optimized polynomial selectively modifies the spectral components of the initial state, favoring low-energy components for ground-state energy estimation or high-energy components for highest-energy estimation. 
Hereafter, we refer to the polynomial associated with the generalized eigenvector $\mathbf{a}$ as \textit{the Krylov polynomial}.

\section{Main results}

\subsection{Overview of the main results}

In this section, we present a framework for tailoring polynomial filters based on geodesic gradient descent, with a particular focus on ground-state energy estimation.

We begin by deriving the key ingredient of our framework in Section~\ref{sec:OLS}: a closed-form solution to the one-step optimal line search (OLS) for the step size $s$ in the geodesic gradient descent update of Eq.~\eqref{eq:gradient_update} to minimize the mean energy cost.
Through the correspondence between geodesic gradient descent and linear polynomial synthesis established in Lemma~\ref{prop:RGD_linear_polynomial}, this optimal step size directly determines the optimal root of the corresponding linear polynomial filter.

Building on this result, in Section~\ref{sec:proposed method}, we develop two strategies for tailoring arbitrary-degree polynomial filters using the closed-form OLS expression: \textit{greedy OLS} (GOLS) and \textit{root-adapted greedy OLS} (RAGOLS).
GOLS sequentially applies the one-step OLS for $K$ iterations to construct a polynomial filter of degree $K$.
Thus, each update is locally optimal with respect to the current state.
However, local optimality at each step does not necessarily guarantee global optimality of the resulting polynomial filter. 
This is further illustrated by the numerical comparison with the Krylov polynomial in Section~\ref{sec:numerical_example}.

To address this limitation, we introduce RAGOLS in Section~\ref{sec:ragols}, a heuristic approach that combines coordinate descent with the permutation invariance of polynomial roots.  
Specifically, the product of linear polynomials remains unchanged under any permutation of its roots, i.e., $\prod_{k=0}^{K-1}(H-\r_{k} I)=\prod_{k=0}^{K-1}(H-\r_{\sigma(k)} I)$, where $\sigma$ denotes a permutation of the root indices. By adaptively updating the roots via OLS, RAGOLS aims to leverage the local optimality, while improving the overall performance of the resulting polynomial filter.

Section~\ref{sec:numerics} investigates the performance of the proposed methods through numerical simulation.
We demonstrate that RAGOLS can outperform the Krylov subspace method in practical settings with limited measurement shots, as is typical in quantum computing in practice.
Notably, this improvement is achieved under the same budget of quantum circuit executions, highlighting the potential of our approach for near-term and early fault-tolerant quantum computers.
Finally, in Section~\ref{sec: numerics_large_system}, we perform numerical experiments to investigate the usefulness of OLS for larger system sizes.

\subsection{Optimal line search for geodesic gradient descent}
\label{sec:OLS}

We derive a closed-form solution to the line-search problem associated with the geodesic gradient descent update in Eq.~\eqref{eq:gradient_update}, namely
\begin{align}
    s_{\text{opt}}=\arg\min_{s\in\mathbb R} C(U(s))\ .
    \label{eq:gradient_line_search}
\end{align}
We refer to this as a line-search problem because the geodesic update defines a one-parameter curve on the optimization manifold, and the line search amounts to finding the optimal point along this curve by varying the step size $s$. 
We call the resulting solution the optimal line search (OLS).

The following proposition provides a closed-form expression for the optimal step size $s_{\mathrm{opt}}$.
The key observation is that the mean-energy cost along the geodesic, for $\ket{\Psi(s)}=U(s)\ket{\Psi}$, can be expressed in terms of the first three moments of the energy distribution for a pure state~$\ket{\Psi}$:

\begin{align}\label{eq:std_moments}
   \begin{split}
       E_\Psi&=\bra\Psi H\ket\Psi\ , \\ \Var &= \bra\Psi H^2\ket\Psi-E_\Psi^2\ , \\
    S_\Psi &=\frac{\bra{\Psi}(H-E_\Psi)^3\ket{\Psi}}{\sqrt{\Var}^3}       \ .
   \end{split} 
\end{align}

For clarity, instead of using the notation $C(U(s))$ introduced in Eq.~\eqref{eq:cost_1} of Section~\ref{sec:ggu_overview}, we write the cost as 
\begin{equation}
    E_{\Psi}(s)=\braket{\Psi(s)|H|\Psi(s)}\ . \label{eq:mean_energy_re}
\end{equation}
By definition, $E_{\Psi}(s)=C(U(s))$ and $E_{\Psi}(0)=E_{\Psi}$.
This notation also makes explicit the dependence of the cost on the energy moments of the initial state.

\begin{figure*}[t]
    \centering
    \includegraphics[width=0.90\linewidth]{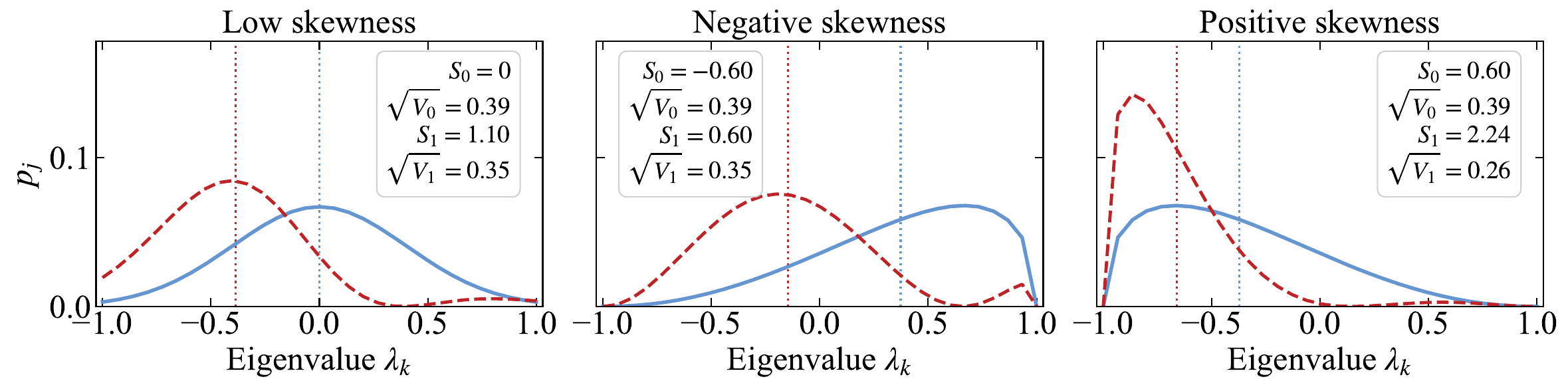}
    \caption{\textbf{Energy distributions of three initial states in the eigenbasis of $H$}. The solid and red dotted curves show the distributions before and after one OLS step, respectively. Each panel plots the squared overlap $p_j$ against the corresponding eigenvalue $\lambda_j$ of $H$. 
    The labels $S_0, V_0$ and $S_1, V_1$ denote the skewness and variance before and after the update by Eq.~\eqref{eq:gradient_update}, respectively. The vertical lines correspond to the mean energy before and after applying the OLS step. 
    All initial states have the same energy variance. From left to right: nearly symmetric, negatively skewed, and positively skewed distributions. The update in Eq.~\eqref{eq:gradient_update} with optimal $s_{\mathrm{opt}}$ shifts the distributions toward lower energies, with the skewness influencing the magnitude of the energy reduction.  }
    \label{fig1: skewness examples}
\end{figure*}

\begin{proposition} [Optimal step size $s$ for geodesic gradient descent update]\label{prop:energy-gain-s}
The mean energy cost in Eq.~\eqref{eq:mean_energy_re} is given by
\begin{equation}
\begin{split}
    &E_{\Psi}(s) 
    = E_{\Psi}+\\&\sqrt{\Var} \left[\frac{S_\Psi}{2}-\sqrt{\frac{S_\Psi^2}{4}+1}\,\sin\left(2s\sqrt{\Var}+\alpha_\Psi\right)\right]\ ,  \label{eq: energy-difference-s}
\end{split}
\end{equation}
where $E_\Psi$, $\Var >0$, and $S_\Psi$ are defined in Eq.~\eqref{eq:std_moments} and the phase $\alpha_\Psi = \arctan\left(\frac{S_\Psi}{2}\right)$.
The minimum of $E_{\Psi}(s)$ is achieved by the optimal step size,
\begin{align}
    s_{\mathrm{opt}} = \frac{\pi/2-\arctan(\frac{S_\Psi}{2}) +2k\pi}{2\sqrt{V_\Psi}}, \quad k\in \mathbb{Z} \ .
    \label{eq: energy-OLS-s}
\end{align}

\end{proposition}
The proof is provided in Appendix~\ref{app: energy-gain-s}. Proposition~\ref{prop:energy-gain-s} provides an interesting physical interpretation of the optimal step size: the optimality is determined by the statistical moments of the energy distribution associated with the state $\ket{\Psi}$.
Indeed, in the eigenbasis $\{|\lambda_{j}\rangle\}$ of the Hamiltonian, any normalized state $\ket{\Psi}$ induces a classical probability distribution
\begin{equation}
    p_{j}=|\braket{\Psi|\lambda_{j}}|^2, \quad \sum_{j=0}^{N-1}p_j=1 \ . \label{eq:cls_dist_state}
\end{equation}
The moments in Eq.~\eqref{eq:std_moments} therefore characterize the statistical properties of this distribution, and thus determine the optimal step size in Eq.~\eqref{eq: energy-OLS-s}.
In particular, the OLS is attained when the sine term in Eq.~\eqref{eq: energy-difference-s} reaches its maximum, and the corresponding minimum energy is given by
\begin{align}
 \min_{s\in\mathbb R}E_\Psi(s) &= E_\Psi  - \sqrt{\Var }\left(\sqrt{1+\tfrac14S_\Psi^2}-\tfrac12{S_\Psi} \right)\ .\label{eq max OLS} 
\end{align}

To further elucidate the dependence on the moments, we numerically investigate how the energy distribution in Eq.~\eqref{eq:cls_dist_state} changes under a geodesic gradient descent update with the optimal step size $s_{\mathrm{opt}}$. 
Fig.~\ref{fig1: skewness examples} illustrates the distributions before and after the update for the three different skewness regimes.
Those results indicate that the variance sets the scale of the energy reduction in a single step, while the skewness determines how this reduction is affected by the asymmetry of the energy distribution. 
For a symmetric distribution, the energy decreases by exactly $\sqrt{V_{\Psi}}$; negative skewness enhances this reduction, whereas positive skewness suppresses it. In particular, the skewness becomes increasingly positive as the state approaches the ground state.
This behavior highlights the role of the energy distribution's skewness in the convergence of geodesic gradient descent.

Next, building on the equivalence between the geodesic gradient descent update and a linear polynomial in Lemma~\ref{prop:RGD_linear_polynomial}, we provide an optimal root for a linear polynomial $H-\r I$.
A rigorous proof is provided in Appendix~\ref{sec: OLS-in-tau}.
For clarity, we here denote the mean energy as a function of $r$:

\begin{equation}
    E(\r) = \braket{\Psi(\r)|H|\Psi(\r)}\ , \label{eq:energy_tau}
\end{equation}
where $\ket{\Psi(\r)}= \frac{(H-\r I)\ket\Psi}{\|(H-\r I)\ket\Psi\|}$.
For an appropriate choice of the step size $s$, this state is equivalent, up to a global phase, to $ e^{s[\ket{\Psi}\bra{\Psi}, H]}\ket{\Psi}$.
By definition, we have $E(\infty)=E_{\Psi}$ and $E(\r)=C(U(s))$ for $s$ in Eq. \eqref{eq tau to s}.

\begin{proposition}[Optimal root $\r$ for a linear polynomial]\label{prop:energy-OLS-tau}
The mean energy cost in Eq.~\eqref{eq:energy_tau} is given by
\begin{equation}\label{eq:energy-difference-tau}
      E(\r)=E_\Psi+ \sqrt{V_\Psi}\frac{S_{\Psi}-2t}{1+t^2} \ ,
    \end{equation}
    where $t=(\r-E_{\Psi})/\sqrt{V_{\Psi}}$. The minimum of $E(\r)$ is attained at the optimal root 
    \begin{align}
    \begin{split}
        \r_\mathrm{opt}
        =E_\Psi+\frac{\sqrt{V_\Psi}}{2}\Bigl(S_\Psi+\sqrt{S_\Psi^2+4}\Bigr) \ .
        \label{tau OLS EVS definition}
        \end{split}
    \end{align}
\end{proposition}

\begin{figure}[t]
    \centering
    \includegraphics[width=0.9\linewidth]{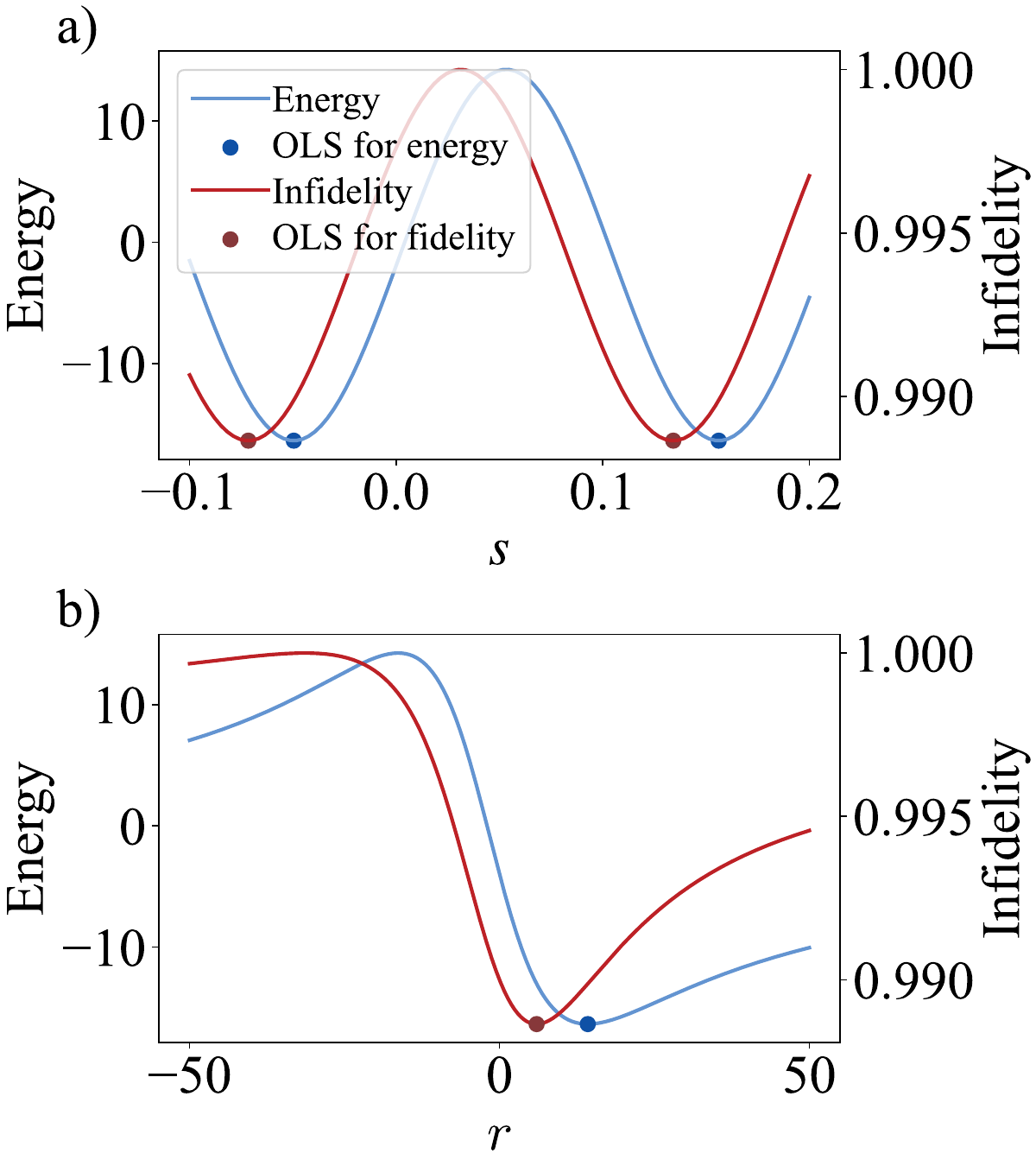}
    \caption{\textbf{Different optimal points for mean-energy minimization and fidelity maximization.} (a) The mean energy $E_{\Psi}(s)$ and the infidelity $1-F_{\Psi}(s)$ along the geodesic gradient descent trajectory are shown as functions of the step size $s$. (b) The same quantities are shown as functions of the linear polynomial root $\r$. The data are obtained using a random $L=8$ qubit Hamiltonian, sampled as a GUE matrix via $H=(A+A^\dagger)/2$, where the entries of $A$ are independent complex Gaussian variables and an initial pure state $\Psi$ drawn from the uniform distribution over the unit sphere in $\mathbb C^{2^L}$.
    The two cost functions attain their optima at different points in both parameterizations.}
    \label{fig:OLS landscape}
\end{figure}

We note that minimizing the mean energy does not necessarily maximize the ground-state fidelity. 
To make this distinction explicit, we consider the fidelity
\begin{equation}
    F_{\Psi}(s):=|\braket{\lambda_{0}| \Psi(s) }|^2, \quad F_{\Psi}= F_{\Psi}(0)=|\braket{\lambda_{0}| \Psi }|^2 \ , \label{eq:fid}
\end{equation}
where $|\lambda_{0}\rangle$ is the ground state of $H$.
The following proposition gives an explicit expression for the fidelity as a function of the step size $s$, together with the corresponding optimal step size and polynomial root.
The proof is provided in Appendix~\ref{sec:proof_fidelity_maximization}.

\begin{proposition}[Optimal step size $s$ and linear polynomial root $r$ for fidelity maximization via geodesic gradient descent update]\label{prop:fidelity-gain-s}
    The fidelity between the ground state $\ket{\lambda_0}$ and the state obtained after the geodesic gradient descent update in Eq.~\eqref{eq:gradient_update}, as shown in Eq.~\eqref{eq:fid}, is given by
  \begin{align}
    F_{\Psi}(s)=\left[1+\frac{(E_{\Psi}-\lambda_0)^2}{\Var}\right]\sin^2\left(s\sqrt{\Var}+\theta_\Psi\right)F_\Psi\ .
    \label{eq:1 step fidelity}
    \end{align}  

    Consequently, the optimal step size for $s$ and the corresponding polynomial root $\r$ are, respectively, given by
    \begin{align}\label{eq:sopt_fidelity}
    s_{\mathrm{opt}}^{(F)} &= \frac{(2l+1)\pi-2\theta_\Psi}{2\sqrt\Var},\quad l\in\mathbb Z\ , \\
    \r_{\mathrm{opt}}^{(F)} &=E_{\Psi} + \frac{V_{\Psi}}{E_{\Psi}-\lambda_0}\ ,
\end{align}
where $\lambda_{0}$ is the ground-state energy and the angle $\theta_\Psi\in [0,\frac{\pi}{2}]$ satisfies $\tan{\theta_\Psi}=\frac{\sqrt{\Var}}{E_\Psi-\lambda_0}$.
\end{proposition}   

Combining Proposition~\ref{prop:energy-gain-s} with Proposition~\ref{prop:fidelity-gain-s}, we obtain the difference between the step sizes that optimize the mean energy and the ground-state fidelity:
\begin{align}
    \Delta_{E-F}&= s_{\mathrm{opt}} -s_{\mathrm{opt}}^{(F)} \nonumber  \\
    &=\frac{1}{2\sqrt\Var}\Big[2\arctan\frac{\sqrt\Var}{E_\Psi-\lambda_0} \nonumber \\
     &\quad -\arctan\frac{S_\Psi}{2}-\frac{\pi}{2}+2m\pi\Big]\ ,\quad m\in\mathbb Z\ .
\end{align}
Numerical results in Fig.~\ref{fig:OLS landscape} also illustrate this difference.

However, the fidelity-optimal scheduling requires prior knowledge of the ground-state energy, which is precisely the quantity we aim to estimate. Such information is therefore unavailable in practice; if it were available, the estimation task would already be complete. For this reason, we focus on optimizing the mean energy hereafter.

\subsection{Proposed methods: Tailoring polynomial filters based on optimal line search}
\label{sec:proposed method}

We now exploit the OLS solution to develop a framework for tailoring polynomial filters. 
Specifically, we propose two approaches:  \textit{greedy OLS} (GOLS) and \textit{root-adapted greedy OLS} (RAGOLS).

First, we introduce GOLS, which applies the OLS solution iteratively to construct polynomial filters.
We then discuss the limitations of GOLS to motivate the second approach, RAGOLS, which is introduced in the final subsection.

\subsubsection{Greedy OLS}\label{sec gols}
The first method, GOLS, constructs a polynomial filter by sequentially applying geodesic gradient descent updates in Eq.~\eqref{eq:poly_ggdu}.
In this approach, the OLS solution determines the root of the corresponding linear polynomial at each step.

Specifically, we construct a degree-$K$ polynomial of the form
\begin{equation}
    P_{K}(H) = \prod_{k=0}^{K-1}(H-\r_{k} I) \ ,
\end{equation}
where each root $\r_k$ is determined by the OLS solution at the corresponding iteration and $P_0(H) = I$. 
At iteration $k$, we evaluate the moments $E_{\Psi_{k}}, V_{\Psi_{k}}$ and $S_{\Psi_{k}}$ of the current state $\ket{\Psi_k} = P_k(H)\ket{\Psi_0}/\|P_k(H)\ket{\Psi_0}\|$ using Eq.~\eqref{eq:std_moments}. 
These moments determine the root,
\begin{equation}
     \r_k = \text{OLS}_\r(E_{\Psi_{k}},V_{\Psi_{k}},S_{\Psi_{k}})\ , \label{eq:opt_tau_GOLS}
\end{equation}
where the function $ \text{OLS}_\r$ is defined by the closed-form solution in Eq.~\eqref{tau OLS EVS definition}, i.e.,
\begin{equation}
    \text{OLS}_\r (x,y,z)= x + \frac{\sqrt{y}}{2}\left(z+ \sqrt{z^2+4}\right) \ .
\end{equation}
We then update the degree-$k$ polynomial $P_k(H)$ by applying the corresponding linear factor $H-\r_kI$, 
\begin{align}
    P_{k+1}(H)=(H-\r_kI)P_k(H)\ .
    \label {recursive gols definition}
\end{align}
After $K$ iterations, GOLS yields the polynomial filter $P_K(H)$, expressed as a product of linear polynomials.
The key characteristic of this approach is that each linear polynomial is chosen to be locally optimal for the state at the corresponding iteration, according to the one-step OLS solution.

\subsubsection{A motivating example for alternatives: Limitations of GOLS}
\label{sec:numerical_example}

Although GOLS applies the OLS procedure at every iteration, this only ensures local optimality at each individual step. 
Namely, it does not necessarily imply that the resulting polynomial filter is globally optimal.

To illustrate the difference between sequential local optimality and global optimality, we perform numerical simulations to compare GOLS with the Krylov subspace method. 
We choose the latter as a reference because, as discussed in Section~\ref{sec:KSM}, it can be viewed as constructing an optimal polynomial filter of degree $K$, although its numerical implementation can suffer from instability.

\begin{figure}[t]
    \centering
    \includegraphics[width=0.9\linewidth]{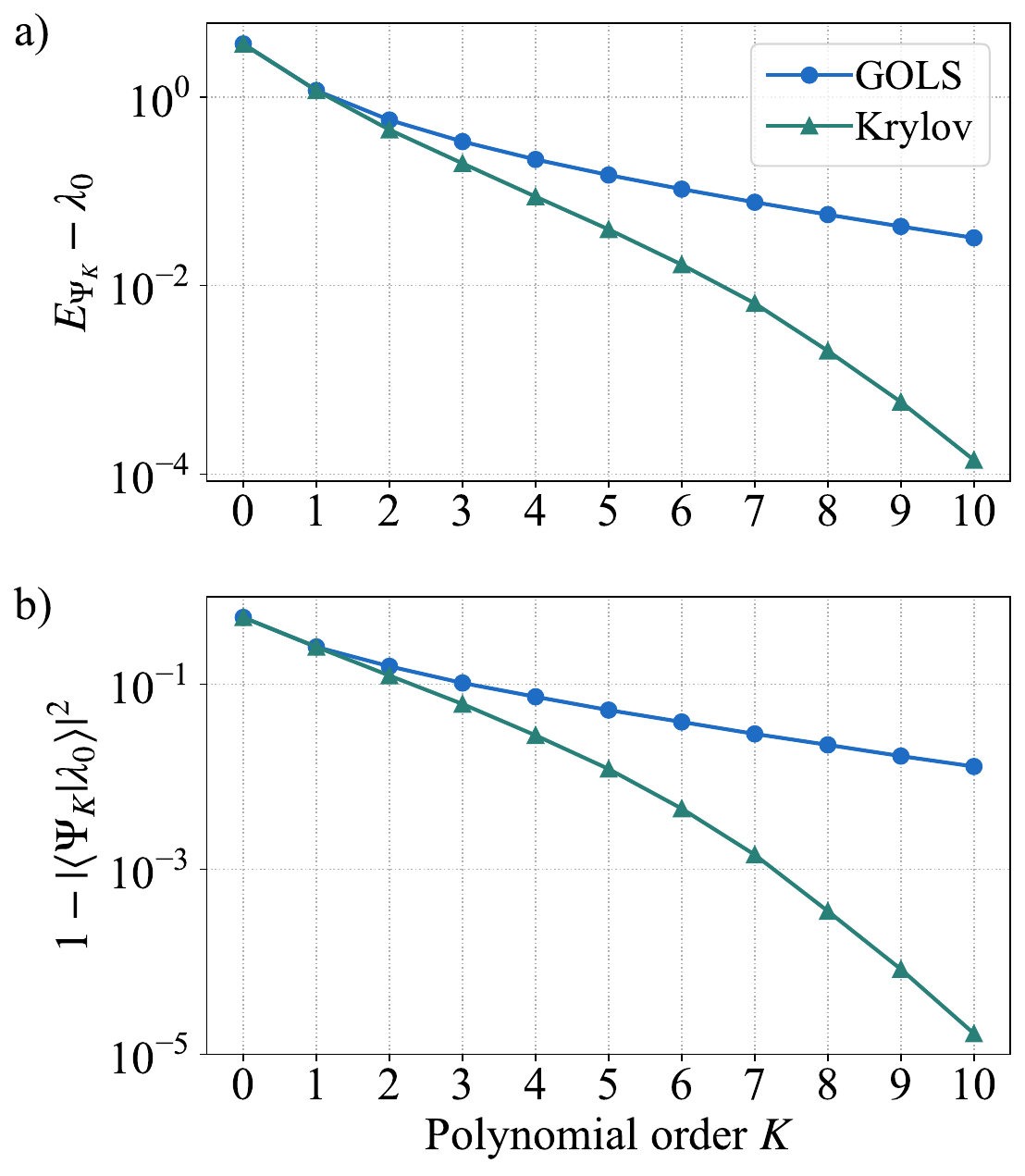}
    \caption{\textbf{Performance comparison between GOLS and the Krylov subspace method.}
    (a) The energy error, defined as the difference between the mean energy and the ground-state energy, and (b) the ground-state infidelity are shown as functions of the polynomial degree $K$ for both methods. The results are obtained using the 16-qubit Heisenberg Hamiltonian in Eq.~\eqref{eq: heisenberg model}. }
    \label{fig: GOLS vs Lanczos}
\end{figure}

We consider the Heisenberg model
\begin{align}
    H=\sum^{L-1}_{i=1}\left(X_iX_{i+1}+Y_iY_{i+1}+Z_iZ_{i+1}\right)\ ,
    \label{eq: heisenberg model}
\end{align}
with $L=16$ and the physically motivated initial state $\ket{\Psi_{0}}=(\ket{10}-\ket{01})^{\otimes L/2}/2^{L/4}$.
Fig.~\ref{fig: GOLS vs Lanczos} compares the energies obtained from the GOLS and Krylov polynomials for degrees $K=1,\ldots,10$. 
Due to global optimality of the Krylov polynomial, it yields better energy than those obtained using GOLS. 
The gap becomes more pronounced as the degree $K$ increases.
We interpret this by saying that GOLS is too greedy: it is locally optimal but not globally optimal.

\begin{figure}[t]
    \centering
    \includegraphics[width=0.9\linewidth]{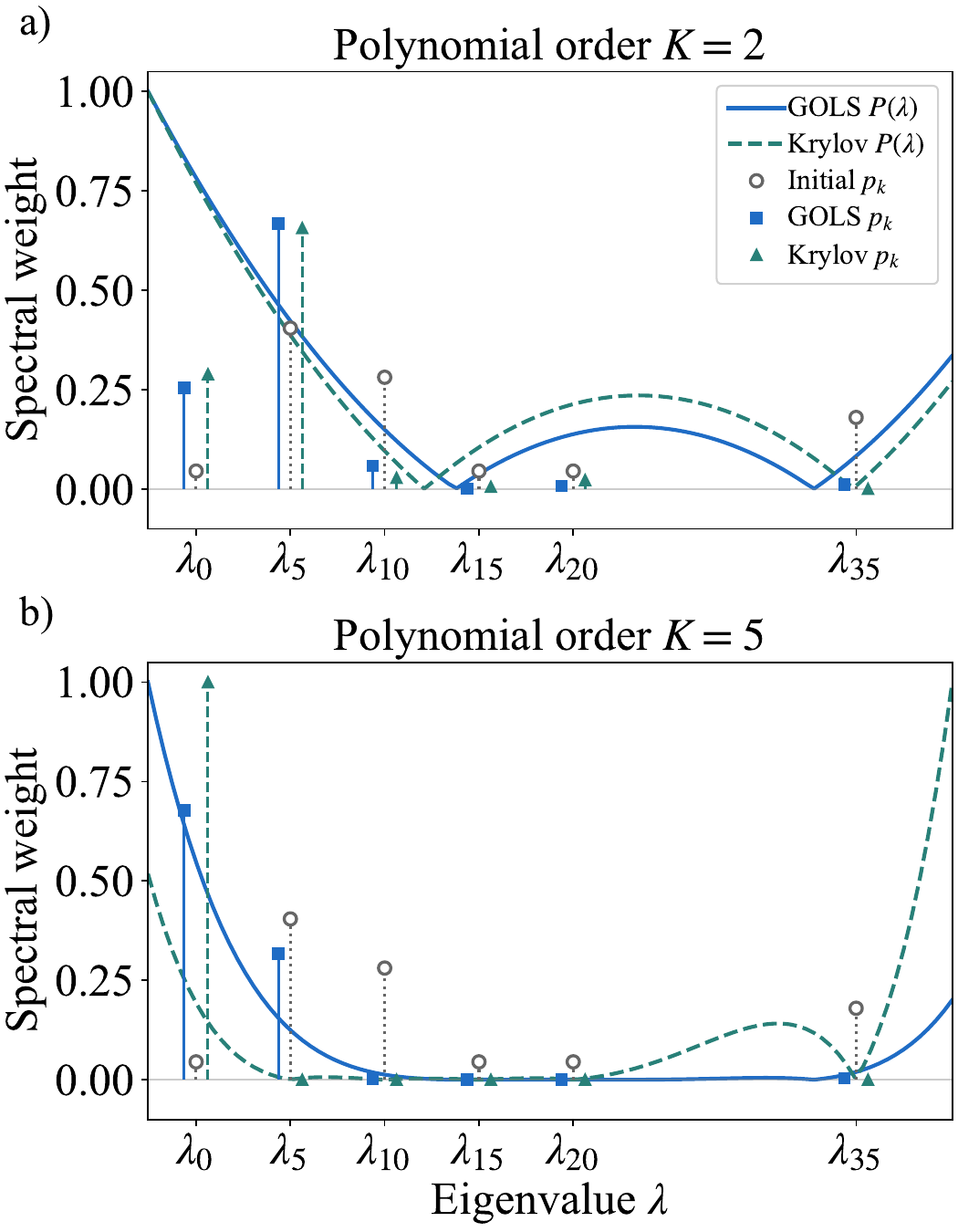}
    \caption{\textbf{Polynomial filters constructed by GOLS and the Krylov subspace method.}
    The polynomial filters have degrees (a)~$K=2$ and (b)~$K=5$, and obtained for a diagonal 8-qubit Hamiltonian with $2^8$ equally spaced eigenvalues in $[-1,1]$ and the initial state of Eq.~\eqref{eq:motivating_eg_init_state}.
    Lines show $|P_K(\lambda)|$ for GOLS (solid) and the Krylov subspace method (dashed), each normalized to its maximum over the plotted range.
    Markers show the spectral weights $p_k = |\langle \lambda_k | \Psi_0 \rangle|^2$ of the initial state (open circles) and of the normalized filtered states $P_K(H)\ket{\Psi_0}/\|P_K(H)\ket{\Psi_0}\|$ for GOLS (squares) and Krylov (triangles), at the six eigenstates in the support of $\ket{\Psi_0}$.
    For $K=2$ the two filters nearly coincide.
    For $K=5$ the Krylov filter vanishes near $\lambda_5$, $\lambda_{10}$ and $\lambda_{35}$ but stays large between $\lambda_{20}$ and $\lambda_{35}$, where $\ket{\Psi_0}$ has no weight, and it gives a higher ground-state weight than GOLS. }
    \label{fig:polynomial filters}
\end{figure}

To further illustrate this difference, we visualize the polynomial filters constructed by GOLS and the Krylov subspace method for $K=2$ and $K=5$.
Fig.~\ref{fig:polynomial filters} shows the results for a diagonal 8-qubit Hamiltonian with a linearly spaced spectrum in $[-1,1]$, using the initial state 
\begin{equation}
    \begin{split}
    \ket{\Psi_{0}}&=(0.1\ket{\lambda_0}+0.3\ket{\lambda_5}+0.25\ket{\lambda_{10}}+0.1\ket{\lambda_{15}}\\&+0.1\ket{\lambda_{20}}+0.20\ket{\lambda_{35}})/\mathcal{N} \ , 
    \end{split}
    \label{eq:motivating_eg_init_state}
\end{equation}
with $\mathcal{N}$ the normalization.
Here, the amplitudes for the initial state are chosen to provide an illustrative example.

For $K=1$, the polynomial filters constructed by GOLS and the Krylov subspace method coincide; for $K=2$, GOLS performs only two locally optimal updates, so its polynomial filter remains similar to the Krylov polynomial.
However, the difference becomes more pronounced for $K=5$. 
The GOLS polynomial strongly suppresses the higher-energy components across the spectrum, whereas the Krylov polynomial takes the initial state's spectral support into account and selectively suppresses the components associated with $\lambda_5$, $\lambda_{10}$, $\lambda_{15}$, $\lambda_{20}$ and $\lambda_{35}$. 
In other words, the Krylov polynomial adapts to the spectral distribution of the initial state, focusing its suppression on the eigenstates that actually contribute to it. 
Consequently, the Krylov polynomial can take nonzero values in the energy region between $\lambda_{20}$ and $\lambda_{35}$, where the initial state has no support. 
These results motivate improving GOLS to better capture the global structure of the polynomial-filter optimization problem.

\subsubsection{Root-Adapted greedy OLS (RAGOLS)}
\label{sec:ragols}

To address the limitation of GOLS discussed in the previous subsection, we propose a method termed RAGOLS. 
Our goal here is to achieve globally optimal performance over the Krylov subspace.

The central idea is to formulate polynomial filter construction as an optimization over the polynomial roots and perform \textit{coordinate descent} by employing the OLS solution as an exact coordinate minimizer. 
This leads to a cyclic coordinate-descent procedure for adapting the roots.

Specifically, consider a set of $K$ roots,
\begin{equation}
    \mathbf{r} = (\r_0, \r_1, \ldots, \r_{K-1})\ ,
\end{equation}
which define a polynomial filter
\begin{equation}
    P_{K}(H,\mathbf{r})= \prod_{i=0}^{K-1}(H-\r_i I) \ .
\end{equation}
The corresponding normalized state and its mean-energy cost are given by
\begin{align}
\ket{\Psi_{K}(\mathbf{r})} =
\frac{ P_{K}(H,\mathbf{r})\ket{\Psi_0}}
     {\left\|P_{K}(H,\mathbf{r})  \ket{\Psi_0} \right\|}\ ,
     \label{root parametrized psi}
\end{align}
and
\begin{equation}
    E( \mathbf{r} ) = \braket{\Psi_{K}(\mathbf{r})|H|\Psi_{K}(\mathbf{r})} \ ,
\end{equation}
respectively.
Now, our objective is to minimize $ E( \mathbf{r} ) $ over the roots $\mathbf{r}$.
In general, the roots obtained from GOLS do not achieve this minimum, and the resulting polynomial is therefore not globally optimal.
Nevertheless, the OLS solution can be used to improve GOLS through \textit{coordinate descent},  an optimization method in which one root is optimized at a time while all other roots are held fixed; this procedure is repeated cyclically over the roots.

To perform coordinate descent, we exploit the permutation invariance of the polynomial factors.
Since any two linear polynomials in the same Hamiltonian commute, regardless of their roots, we have
\begin{equation}
    \prod_{k=0}^{K-1}(H-\r_{k} I)=\prod_{k=0}^{K-1}(H-\r_{\sigma(k)} I) 
\end{equation}
for any permutation $\sigma$ of the root indices.
Therefore, permuting the roots does not change the final polynomial or the corresponding filtered state.

Importantly, the OLS solution of each root depends on the intermediate state to which its corresponding linear factor is applied. 
For example, consider exchanging $\r_2$ and $\r_3$.
In the original ordering, $\r_2$ is obtained by applying OLS to the intermediate state $\ket{\Psi_{2}}$, and is therefore optimal for the update from $\ket{\Psi_2}$ to $\ket{\Psi_3}$.
However, after exchanging the two roots, $(H-\r_3 I)\ket{\Psi_2}$ with normalization is generally no longer optimal for $\ket{\Psi_2}$.
Moreover, since the intermediate states generated by the subsequent factors after $\r_{3}$ may differ, the roots obtained from the original OLS sequence are not necessarily locally optimal in the new ordering.
Although the final state and the overall polynomial filter remain unchanged, this permutation allows us to explore other root configurations and potentially further reduce $E(\mathbf{r})$.

Building on the idea of coordinate descent and the permutation invariance of the polynomial factors, we propose RAGOLS, which performs cyclic coordinate descent over the roots. We initialize the root vector using the roots obtained from GOLS, denoted as $\mathbf{r}^{(0)}=(\r_{0}^{(0)},\r_{1}^{(0)}\ldots \r_{K-1}^{(0)})$.
We then perform the following two-step procedure $N_\text{RA}$ times:
\begin{enumerate}
    \item \textbf{Cyclic permutation:} Cyclically shift the roots to obtain the permuted root vector $\tilde{\mathbf{r}}^{(j)}=(\r_{1}^{(j)},\ldots, \r_{K-1}^{(j)}, \r_{0}^{(j)})$ at iteration $j$.
    \item \textbf{OLS root update: } Using Eq.~\eqref{root parametrized psi}, define the intermediate state from the first $K-1$ roots of the permuted vector $\tilde{\mathbf{r}}^{(j)}$,
    \begin{align}
        \ket{{\Psi}_{K-1}(\tilde{\mathbf{r}}^{(j)})} =
\frac{ \prod_{i=0}^{K-2} (H-\r_{i+1}^{(j)}I) \ket{\Psi_0}}
     {\left\|\prod_{i=0}^{K-2} (H-\r_{i+1}^{(j)}I)\ket{\Psi_0} \right\|}\ .
    \end{align}
   We then apply OLS to this state to renew the remaining root,
    \begin{equation}
        \mathbf{r}^{(j+1)}=(\r_{1}^{(j)},\ldots, \r_{K-1}^{(j)}, \eta ) \ , 
    \end{equation}
    where $\eta = \mathrm{OLS}_{\r}(\tilde{E}^{(j)},\tilde{V}^{(j)},\tilde{S}^{(j)})$.
    Here, $\tilde{E}^{(j)}$, $\tilde{V}^{(j)}$ and $\tilde{S}^{(j)}$ are the first three moments of the state $\ket{\Psi_{K-1}(\tilde{\mathbf{r}}^{(j)})}$ defined in Eqs.~\eqref{eq:std_moments}.
\end{enumerate}

While the cyclic permutation does not change the energy of the filtered state, the resulting reordering allows us to select a new coordinate for the subsequent update.
The use of OLS then minimizes the energy with respect to the selected coordinate while keeping all other roots fixed. 
Therefore, each iteration satisfies
\begin{equation}
    E( \mathbf{r}^{(j+1)} ) \le E( \mathbf{r}^{(j)} ) \ .
\end{equation}
The energy is thus monotonically non-increasing throughout the procedure. 
We emphasize that this monotonicity guarantee does not a priori imply global optimality of the resulting polynomial, as characterized by the Krylov subspace method.
Instead, RAGOLS provides a systematic way to improve upon the initial GOLS polynomial, while retaining the use of OLS.

\begin{figure*}
    \centering
    \includegraphics[width=1.\linewidth]{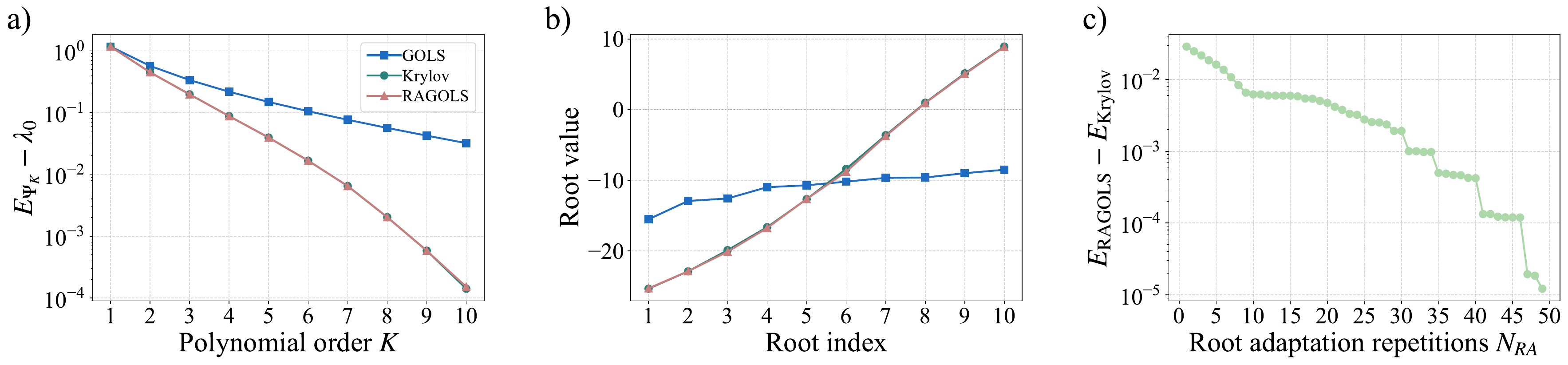}
    \caption{\textbf{Root adaptation drives the GOLS polynomial toward the globally optimal Krylov polynomial.}
Results for the 16-qubit Heisenberg Hamiltonian of Eq.~\eqref{eq: heisenberg model} are shown.
(a)~The energy error $E_{\Psi_K} - \lambda_0$ is shown as a function of the polynomial degree $K$. RAGOLS approaches the energy of the optimal Krylov polynomial after $N_\text{RA}=50$ root adaptation rounds.  
(b)~The roots of the degree-$K=10$ polynomial filters obtained from GOLS, the Krylov subspace method, and RAGOLS are shown in ascending order.
The RAGOLS roots almost coincide with the Krylov roots, suggesting a convergence to the optimal polynomial.
(c)~The energy difference $E_{\mathrm{RAGOLS}} - E_{\mathrm{Krylov}}$ for $K=10$ is shown as a function of the number of root-adaptation repetitions.
The difference decreases monotonically, as guaranteed by the method, from about $10^{-1}$ to below $10^{-5}$.}
    \label{fig:roots_comparision}
\end{figure*}

Next, we numerically investigate whether RAGOLS can produce a polynomial filter that closely approximates the globally optimal Krylov polynomial.
In the same setting as in Eq.~\eqref{eq: heisenberg model}, Fig.~\ref{fig:roots_comparision} compares the roots obtained from GOLS, RAGOLS, and the Krylov subspace method. 
We note that the polynomials constructed by GOLS and RAGOLS have real roots by construction, while the Krylov polynomial also has only real roots, provided that the Krylov vectors are linearly independent, as shown in Appendix~\ref{sec:proof-real_roots}.
We observe that the roots obtained from RAGOLS are considerably closer to those of the Krylov polynomial than those obtained from GOLS. 
For clarity, we sort the sets of roots in ascending order, since the ordering of the roots does not affect the resulting polynomial. 
We also observe that the energies obtained from RAGOLS and the Krylov subspace method are quite similar.
Empirically, the number of root-adaptation iterations $N_\text{RA}$ should be larger than the degree, e.g. two to five times larger for RAGOLS to converge towards the global optimum. 
These results suggest that root adaptation can substantially reduce the discrepancy between the GOLS solution and the Krylov polynomial.

\subsection{Numerical demonstration of the proposed methods}
\label{sec:numerics}

In this section, we numerically investigate the effectiveness of our proposed methods for ground-state energy estimation, with particular focus on their robustness to finite-shot measurement noise.
Specifically, we demonstrate that RAGOLS can outperform the Krylov subspace method under the same measurement-shot budget.

We begin by elaborating on the motivation for this comparison.
In the ideal setting, where the Hamiltonian moment $M_n=\braket{\Psi_0|H^n|\Psi_0}$ can be obtained exactly, the Krylov subspace method yields the minimum Rayleigh quotient within the Krylov subspace.
However, the statistical errors in the estimated moments can compromise the optimality of the resulting Krylov polynomial.
Since finite-shot statistical uncertainty is inherent to quantum computing in general, its effects must be taken into account in practice.
Moreover, for large Krylov space dimensions, the generalized eigenvalue problem in Eq.~\eqref{eq generalized eigenvalue} is numerically unstable and requires regularization, which can further hinder the construction of an optimal polynomial filter.
We therefore compare the methods under finite-shot measurement noise to assess their performance in this practical setting.

In what follows, we first demonstrate how our proposed methods can be implemented using Hamiltonian moments. 
We then present the performance comparison after assessing the resources required to estimate these moments in practice.

\subsubsection{Implementing GOLS and RAGOLS via Hamiltonian moments}
As shown in Sections \ref{sec gols} and~\ref{sec:ragols}, GOLS and RAGOLS iteratively construct the normalized state of the form $\ket{\Psi_k} = P_k(H)\ket{\Psi_{0}}/\|P_k(H)\ket{\Psi_{0}}\|$, where the first three moments (the energy $E_{k}$, the variance $V_{k}$ and the skewness $S_{k}$) are used to determine the polynomial roots through OLS in Eq.~\eqref{eq:opt_tau_GOLS}.
Importantly, the Hamiltonian moments $M_n=\braket{\Psi_0|H^n|\Psi_0}$ provide all the information needed to compute these moments.
Concretely, $E_{k}, V_{k}$, and $S_{{k}}$ can be obtained using the following formulas:
\begin{align} \label{eq:moment_comp}
    E_{k} &= \frac{A_{1}^{(k)}}{A_{0}^{(k)}}\ , \\
    V_{k} &= \frac{A_{2}^{(k)}}{A_{0}^{(k)}} -E_{k}^2\ , \\
    S_{k} &= \frac{A_{3}^{(k)}-3E_{k}A_{2}^{(k)}+2E_{k}^{3}A_{0}^{(k)}}{A_{0}^{(k)} V_{k}^{3/2} } \ , 
\end{align}
where we define
\begin{equation}
    A_{n}^{(k)}= \sum_{m,l=0}^{k} a_{m}^{(k)}a_{l}^{(k)} \braket{\Psi_{0}|H^{m+l+n}|\Psi_{0}}\ .\label{a_k from monomials}
\end{equation}
Here, $a_{m}^{(k)}$ denotes the coefficient of the $m$-th monomial in the polynomial $P_{k}(H)=\sum_{m=0}^{k}a_{m}^{(k)}H^{m}$.
Consequently, Hamiltonian moments up to order $2K+1$ suffice to construct a degree-$K$ polynomial filter via GOLS or RAGOLS.
The Krylov subspace method also requires moments up to the same order for a polynomial of degree $K$. 
Therefore, both methods can be implemented using the same set of Hamiltonian-moment estimates, allowing us to compare their performance under the same measurement budget.


\begin{figure}[!t]
   \raggedright
\begin{tikzpicture}
\node[anchor=south west, inner sep=0pt] at (0.0, 0) {a) If $k$ is even};
    
    \node[anchor=north west, inner sep=0pt] at (0.0, -0.2) {
        \begin{quantikz}
        \lstick{$|0\rangle_a$} & \gate{G} & \gate[2]{U}\gategroup[2, steps=2, style={dashed, rounded corners, inner xsep=4pt}, label style={label position=above, yshift=0.2cm}]{Repeat $k/2$ times} & \gate{R} & \qw & \qw & \gate{G^\dagger} & \qw   & \qw & \meter{} \\
        \lstick{$|\psi_0\rangle$} & \qw & \qw & \qw & \qw & \qw & \qw & \qw &\qw &\qw
    \end{quantikz}
    };
\end{tikzpicture}

\vspace{0.5cm}

\begin{tikzpicture}
\node[anchor=south west, inner sep=0pt, xshift=0cm] at (0, 0) {b) If $k$ is odd};
    
    \node[anchor=north west, inner sep=0pt] (circb) at (0, -0.2) {
        \begin{quantikz}
        \lstick{$|0\rangle_b$} & \qw & \qw & \qw & \gate{H} & \ctrl{1} & \gate{H} & \meter{} \\
        \lstick{$|0\rangle_a$} & \gate{G} & \gate[2]{U}\gategroup[2, steps=2, style={dashed, rounded corners, inner xsep=4pt}, label style={label position=below, yshift=-0.6cm}]{Repeat $\lfloor k/2\rfloor$ times} & \gate{R} & \qw & \gate[2]{U} & \qw & \qw \\
        \lstick{$|\psi_0\rangle$} & \qw & \qw & \qw & \qw & \qw & \qw & \qw
    \end{quantikz}
    };
    \node[anchor=south west, inner sep=0pt] (labelc) at ([yshift=-0.8cm]circb.south west) {c)};

    \node[anchor=north west, inner sep=0pt] at ([yshift=0.0cm]labelc.south west) {
        \includegraphics[width=1.\linewidth]{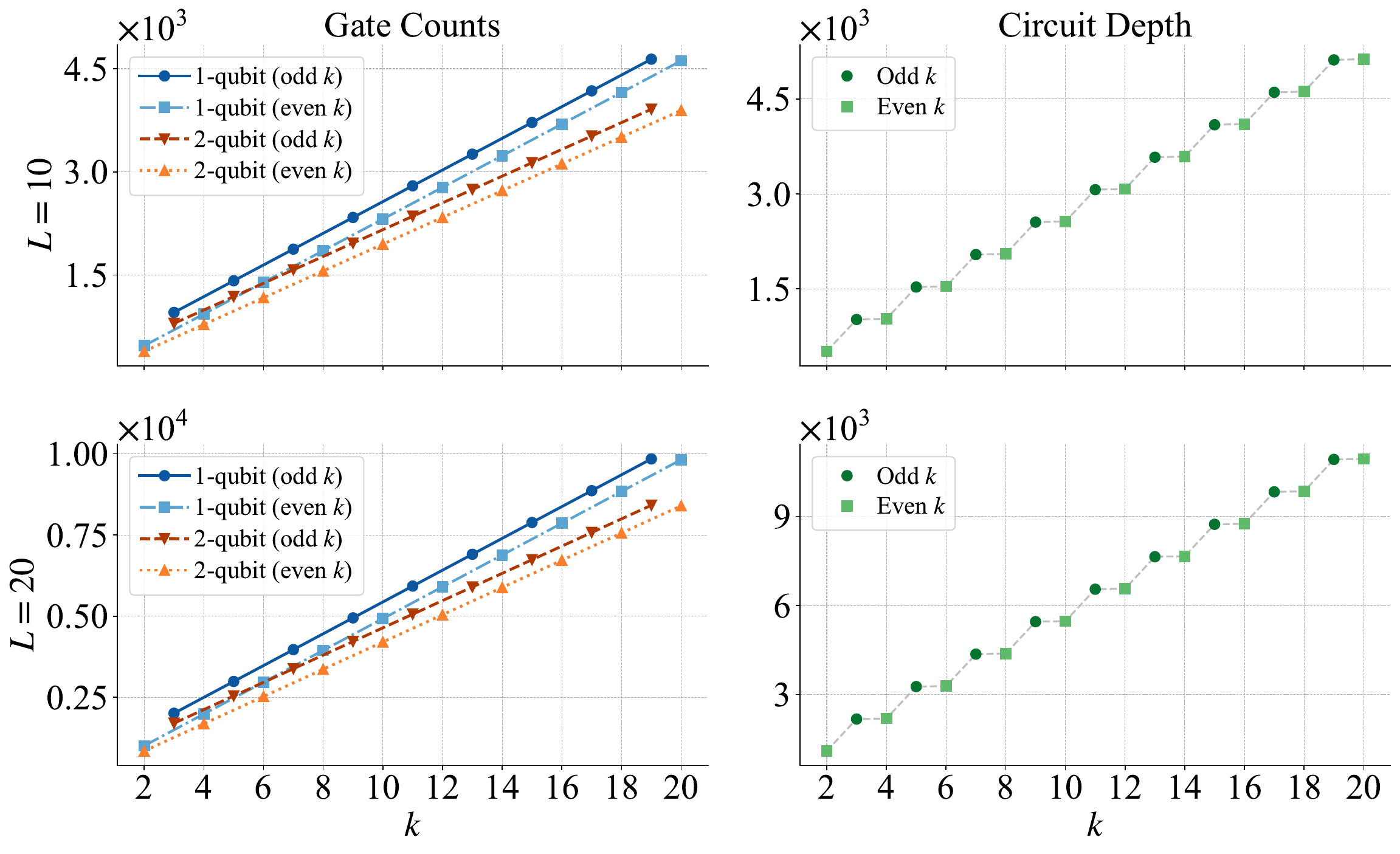}
    };
\end{tikzpicture}  
\caption{\textbf{Quantum circuits for estimating Hamiltonian moments using block encoding.}
The circuits used to estimate $\mathbf{T}_k$ are shown for (a) even $k$ and (b) odd $k$, following the block-encoding construction in Fig.~1 of Ref.~\cite{Kirby_2023}.
Both circuits employ the block-encoding unitary $U$ and the reflection $R$ about the state $\ket{G}=G\ket{0}$. 
For odd $k$, the circuit is repeated for each Pauli term $\mathcal{P}_i$ in the Hamiltonian decomposition in Eq.~\eqref{eq H pauli decomposition}. The subroutine $C_{\mathcal{P}_i}$ is a Clifford circuit that maps $\mathcal{P}_i$ to a diagonal Pauli operator. 
The one- and two-qubit gate counts (left) and circuit depth (right) are shown in (c) as functions of $k$ for block-encoded Heisenberg chains with $L=10$ (top row) and $L=20$ (bottom row) qubits. 
The gate counts and circuit depth scale linearly with $k$, while the number of qubits remains constant, apart from one additional qubit required for the Hadamard test at odd polynomial degrees. 
At $k=10$, the $L=10$ case requires approximately $2\times10^3$ two-qubit gates, $2.7\times10^3$ one-qubit gates, and a circuit depth of $2.8\times10^3$. 
For $L=20$, these resources increase to approximately $4.2\times10^3$ two-qubit gates, $5.6\times10^3$ one-qubit gates, and a circuit depth of $6\times10^3$. The circuits require 20 qubits for $L=10$ and 32 qubits for $L=20$.}
    \label{fig Kirby circuits resources} 
\end{figure}


\subsubsection{Resource requirements for estimating Hamiltonian moments}
We next assess the gate costs of estimating the $k$-th Hamiltonian moment, which is required to construct polynomials using the Krylov subspace method and our proposed methods.
This analysis is motivated by the prospect of implementing these methods on near-term and early fault-tolerant quantum computers, where gate resources are limited.

In this work, we focus on the block-encoding approach proposed in Ref.~\cite{Kirby_2023}.
Block-encoding provides a framework for implementing Hamiltonian $H$ as a sub-block of a unitary matrix $U$, assuming $H$ is expressed as a sum of Pauli operators and has unit spectral radius.
Fig.~\ref{fig Kirby circuits resources}(a) and~\ref{fig Kirby circuits resources}(b) illustrate the quantum circuits for estimating expectation values of Chebyshev polynomials of the Hamiltonian. 
Note that Chebyshev polynomials and monomials form two equivalent polynomial bases; accordingly, expectation values of Chebyshev polynomials provide the information needed to reconstruct the Hamiltonian moments $M_n$.
Hence, these estimates can be used to evaluate the quantities appearing in Eq.~\eqref{a_k from monomials}. 
In Appendix~\ref{sec aquisition}, we provide further details on how the expectation values of Chebyshev polynomials can be used to construct polynomial filters for our proposed methods and the Krylov subspace method.

To estimate the gate counts, which are not provided in Ref.~\cite{Kirby_2023}, we use the Qrisp implementation of Ref.~\cite{petric2026blockencodings} for the compilation of the block-encoding circuit.
Fig.~\ref{fig Kirby circuits resources}(c) presents the gate counts in Qrisp for executing block-encodings $k$ times, which corresponds to the $k$-th Hamiltonian moment.
Our estimates indicate that polynomial filters of degree $k\approx 5$  may be feasible for the Heisenberg model with $L=10$ qubits under the considered gate budgets.
However, as shown in Fig.~\ref{fig:roots_comparision}, this degree yields only a modest improvement in the ground-state energy estimate; on the other hand, $k=10$ requires about 2000 CZ gates and may therefore necessitate early fault-tolerant hardware for successful execution.
Further details of the circuit implementation and the corresponding query complexity in terms of elementary gates are provided in Appendix~\ref{sec aquisition}.

\subsubsection{Performance comparison}
We compare the performance of GOLS, RAGOLS and the Krylov subspace method under a finite measurement-shot budget. 
To this end, we use Qrisp to simulate single-shot measurement outcomes from the circuits in Fig.~\ref{fig Kirby circuits resources}(a) and~\ref{fig Kirby circuits resources}(b). 
We then use these outcomes to estimate the Hamiltonian moments and construct the corresponding polynomial energy filters for each method (see Appendices~\ref{app:krylov_sup} and~\ref{sec:gols_supp}). 
To investigate the effect of statistical noise, we perform 1000 independent rounds of Hamiltonian-moment estimation, each simulating the execution of the entire protocol on quantum hardware. In each round, we estimate every expectation value using $M=10^6$ single-shot measurements.
To address numerical instabilities in these methods, we apply four procedures, including thresholding and whitening; further details are provided in Appendix~\ref{sec:whitening}.

Fig.~\ref{shot evolution KMM vs GOLS hadamard}(a) shows the median and interquartile range of the resulting energies over the 1000 rounds as functions of the polynomial degree $K$, up to $K=10$.
We observe that, for $K\ge3$, the median energies obtained by GOLS and RAGOLS are consistently lower than that obtained by the Krylov subspace method.
However, a downside of GOLS is its sensitivity to statistical noise, which can lead to outlier runs with substantially higher energies.
In contrast, RAGOLS exhibits more stable performance, with less variation in the resulting energies across runs. 
We note that the regularization cutoff $\bar \lambda=0.01$ sets eigenvalues of the overlap matrix $\mathbf{S}$ below this threshold to zero, because $\mathbf{S}$ is ill-conditioned numerically~\cite{Kirby_2023,PRXQuantum.3.020323,QSD}.
We have verified that varying the cutoff does not change the overall trend: RAGOLS, as well as most GOLS runs, achieves an order-of-magnitude improvement in the ground-state energy estimate compared with the standard Krylov subspace method.

We further examine the quality of the states prepared by the polynomial filters obtained from RAGOLS and the Krylov subspace method. 
Fig.~\ref{shot evolution KMM vs GOLS hadamard}(b) shows histograms of the exact energies of the resulting states across the different estimation rounds at selected polynomial degrees. 
These histograms provide a more detailed picture of the state-preparation performance of the two approaches and help explain the behavior observed in Fig.~\ref{shot evolution KMM vs GOLS hadamard}(a). 
RAGOLS produces a large concentration of states with energies close to the ground-state energy. 
In contrast, the energies obtained using the Krylov subspace method are more tightly concentrated, but their distribution is centered farther from the ground-state energy.
In effect, almost no RAGOLS realizations yield a higher energy than the ordinary Krylov approach.

We emphasize that, in the limit of infinitely many measurement shots, the Krylov subspace method should perform optimally and RAGOLS can at best match it.
The finite-shot results, however, are intrinsically more relevant for quantum computing. 
Even when we allowed a considerably larger number of shots $M$, RAGOLS demonstrated a more favorable performance characteristic compared to usual Krylov optimization.
Importantly, despite its larger statistical spread it almost always tailored a polynomial energy filter yielding states with energy substantially smaller than the Krylov subspace method under the same measurement data.

\begin{figure}[t]
    \centering
    \includegraphics[width=0.98\linewidth]{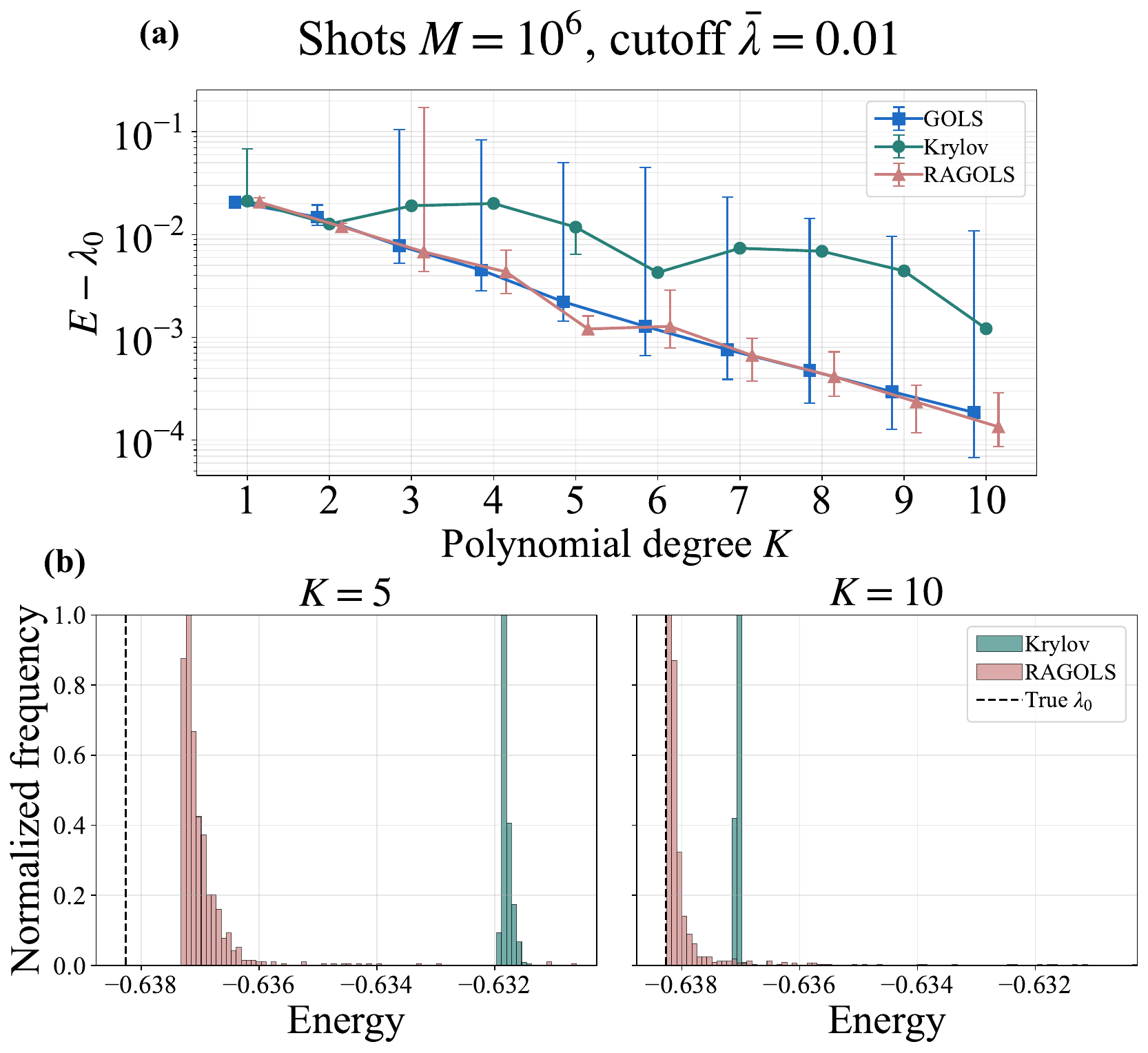}
    \caption{\textbf{Energy comparison of GOLS, RAGOLS and the Krylov subspace method under shot noise.} 
    (a) The energies obtained using the three methods are shown as functions of the polynomial degree. Results are based on 1000 independent runs, with $M=10^6$ shots per Hamiltonian moment and the product of singlets as the initial state. RAGOLS uses 50 root-adaptation rounds per degree. Markers indicate median energies, and error bars denote the 25th and 75th percentiles. The cutoff for thresholding and whitening is set as $\bar{\lambda}=0.01$.
    (b) The histograms show the exact energies of the prepared states at $K=5$ and $K=10$, using the same runs as in (a). Each histogram is normalized to its peak value, and the dashed line indicates the exact ground-state energy $\lambda_0$. The Krylov energies are more concentrated, whereas RAGOLS has a tail toward higher energies but yields lower energies in more than 80\% of runs for all $K>5$.}
        \label{shot evolution KMM vs GOLS hadamard}
\end{figure}

\subsection{Numerical benchmarks of GOLS for large system sizes}
\label{sec: numerics_large_system}

Lastly, we investigate whether the OLS solution is useful for estimating ground-state energy of larger systems.
Specifically, we use matrix product state (MPS) simulations to examine the performance of GOLS for one- and two-dimensional systems.
Since our goal is to assess the usefulness of OLS in classical approaches to larger systems, we focus on GOLS, which directly applies the OLS solution, rather than RAGOLS.

We first consider the one-dimensional Heisenberg $XXZ$ model with $L = 120$ spins,
\begin{equation}
    H = \frac{1}{4} \sum_{i=1}^{L-1} \left( X_i X_{i+1} + Y_i Y_{i+1} + \Delta\, Z_i Z_{i+1} \right) \ ,
\end{equation}
where  $\Delta = \frac{1}{2}$ is the anisotropy parameter.
Using the package \texttt{quimb}~\cite{Gray2018}, we perform density-matrix renormalization group (DMRG) simulations of $H$ to obtain the ground-state energy $\lambda_0$.
We also simulate $H' = (H-\lambda)^2$ with several values of $\lambda$ to obtain the first and second excited-state energies, $\lambda_1$ and $\lambda_2$.
In both cases, we regard convergence to the same energy value with increasing bond dimension as an indication of a reliable estimate of $\lambda_{k}$.
We then evaluate the energy of the filtered state, $\ket{\Psi'}=(H-rI)^K|\Psi_{0}\rangle/\|(H-rI)^K|\Psi_{0}\rangle\|$, as a function of the polynomial degree $K$.
This choice of reference polynomial filter corresponds to the most basic optimization approach in MPS simulations~\cite{SciPostPhys.17.5.135} and can be interpreted as an approximation to imaginary-time evolution through the Euler approximation of the exponential.
As for the initial state, we consider two choices of $\ket{\Psi_{0}}$.
The first is a simple product state consisting of 60 singlets. This state minimizes the energy on the even bonds, but incurs an energy penalty on the odd bonds, resulting in a relatively high mean energy. The second is a relatively cold initial state obtained after a single DMRG sweep for $H$, with the bond dimension restricted to $\chi=16$ and the product of singlets as the starting state. Its mean energy is close to the second excited-state energy $\lambda_{2}$.

\begin{figure}[!h]
    \centering
    \includegraphics[width=1.0\linewidth]{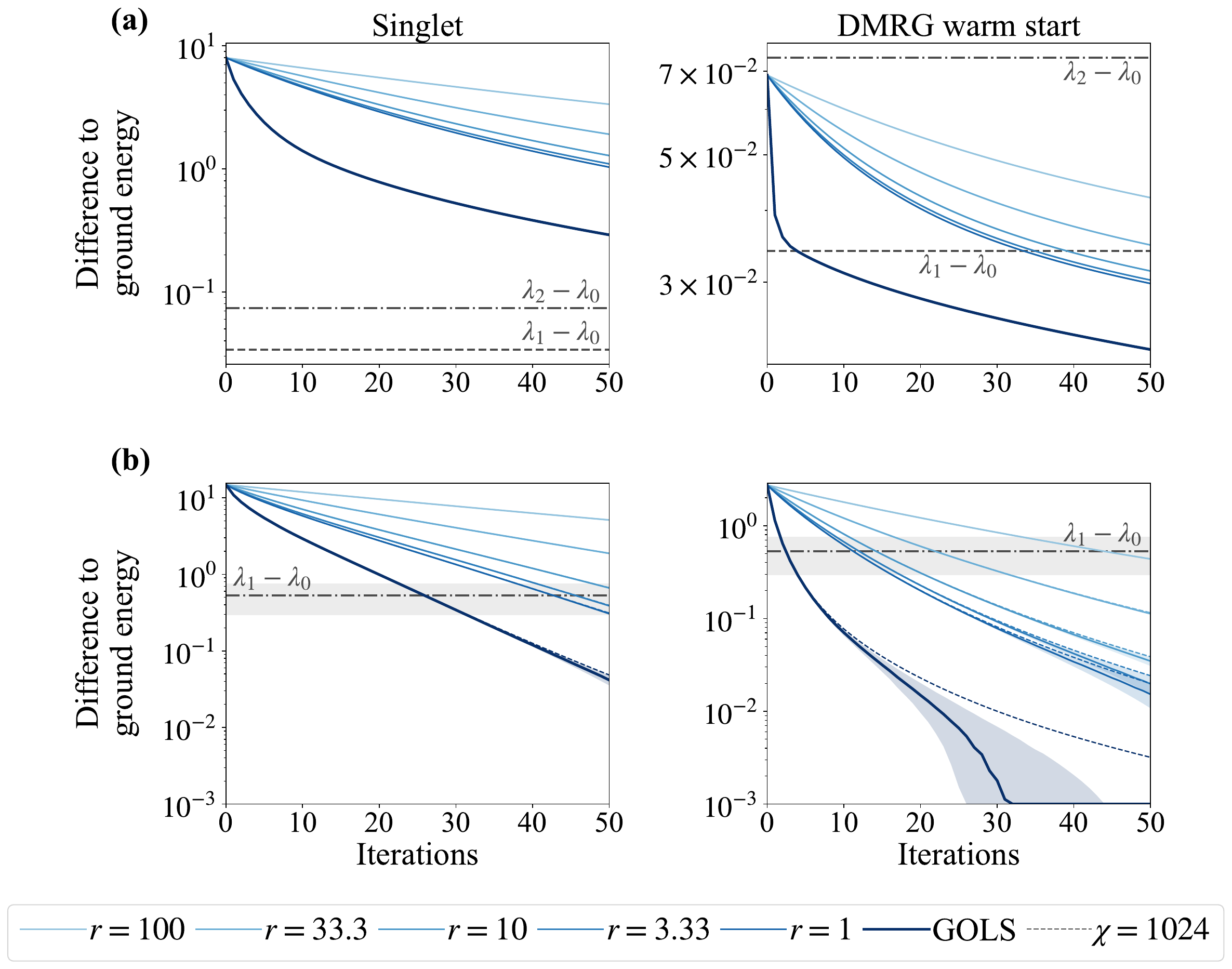}
    \caption{\textbf{Performance of GOLS for the XXZ model ($\Delta=1/2$) in MPS simulations.}
    The energy error $E-\lambda_0$ is shown as a function of the polynomial degree $K$ for GOLS and for fixed-root filters $P_K(H)=(H-rI)^K$ with different values of $r$.
    In each row, the initial state is a product of singlets (left) or a warm start obtained after a single DMRG sweep with bond dimension $\chi=16$ (right).
    (a)~One-dimensional chain with $L=120$ spins. Dashed horizontal lines indicate the first and second excited-state energies $\lambda_1$ and $\lambda_2$.
    (b)~$8\times 8$ square lattice (64 spins) with open boundary conditions. Dashed lines show MPS simulations with bond dimension $\chi=1024$, and solid lines show the extrapolation to $1/\chi\to 0$ using an exponential fit; the reference energy $\lambda_0$ is the DMRG result at $\chi=1024$.
    In all cases, GOLS achieves lower energy errors than the fixed-$r$ filters, among which $r=1$ performs best on the square lattice.}
    \label{fig:GOLS_TN_chain_and_8x8}
\end{figure}

As shown in Fig.~\ref{fig:GOLS_TN_chain_and_8x8}(a), GOLS consistently produces better-tailored polynomial filters than filters with fixed $r$.
Starting from the product of singlets, GOLS does not reach the second excited-state energy $\lambda_2$, even after $K=50$ steps.
With the DMRG warm start, both approaches begin with energies close to $\lambda_{2}$ and reach energies below the first excited-state energy $\lambda_1$.
Notably, GOLS rapidly lowers the energy from approximately $\lambda_2$ to $\lambda_1$ within $K\approx 5$ steps.
Using $E - \lambda_0 \le \frac{1}{2}(\lambda_1-\lambda_0)$ as the criterion for the high-fidelity regime of ground-state preparation~\cite{robbiati2024double}, GOLS reaches this regime at a polynomial degree of $K\approx 50$.

We next consider the XXZ model on an $8\times 8$ square lattice with open boundary conditions
\begin{equation}
    H = \frac{1}{4} \sum_{\langle i,j\rangle} \left( X_i X_j + Y_i Y_j + \Delta\, Z_i Z_j \right),
\end{equation}
where the sum runs over nearest-neighbor pairs and $\Delta = \frac{1}{2}$.
We represent the states as MPS using a row-by-row ordering of the lattice, with maximum bond dimensions $\chi=128,256,512,1024$, and extrapolate the resulting energies to the limit $\chi\to\infty$. 
We use the DMRG result with $\chi=1024$ as the reference energy $\lambda_0$.

We here use two initial states.
The first is a product of $32$ singlets $(\ket{\uparrow\downarrow}-\ket{\downarrow\uparrow})/\sqrt{2}$, arranged on a columnar dimer covering, with singlets placed on every second horizontal bond in each row. Its energy is $E=-20$, corresponding to an energy difference $E-\lambda_0\approx 14.8$, and its overlap with the ground state is $0.004$. The second initial state is a warm start obtained after a single sweep of DMRG with a small bond dimension restricted to $\chi=16$, starting from a random MPS with zero magnetization. This state has an energy difference $E-\lambda_0\approx 2.7$ and a ground-state overlap of $0.56$; it is meant to represent a state closer to the ground-state but still representative of an imperfect initialization where non-trivial energy filtering is required.

Fig.~\ref{fig:GOLS_TN_chain_and_8x8}(b) shows the energy trajectories obtained using the polynomial filter $P_{K}(H)= (H-rI)^{K}$ for various values of $r$.
For the singlet initialization, GOLS reduces the energy difference from approximately $15$ to $0.04$ after $K=50$ steps when extrapolated to $\chi\to\infty$, compared with $0.05$ at $\chi=1024$. 
The error is roughly eight times smaller than that obtained with the best fixed polynomial ($r=1$), which is approximately $0.31$.

For the DMRG warm start, GOLS again exhibits a rapid initial decrease in energy: the energy difference drops from about $2.7$ to below $0.1$ within $K\approx 10$ steps, whereas the fixed-$\r$ polynomials require $K\gtrsim 30$ steps to reach comparable accuracy. At larger $K$, the GOLS curves obtained at finite bond dimensions flatten into plateaus determined by the MPS bond dimension. The plateau decreases from approximately $0.22$ to $0.07$, $0.015$, and $0.003$ for $\chi=128,256,512,1024$, respectively. After extrapolation to $\chi\to\infty$, GOLS reaches an energy accuracy comparable to that of the reference energy (approximately $10^{-3}$) at $K\approx 30$.
These results suggest that the OLS solution is useful for tailoring accelerated energy filtering, even in large two-dimensional systems.

\section{Discussion and outlook}

In this work, we propose two strategies for constructing polynomial filters for ground-state energy estimation. Our approach builds on the connection between geodesic gradient descent on the Riemannian manifold of unitary operators and linear polynomial synthesis. 
To this end, we derive a closed-form solution to the one-step optimal line search (OLS) problem, which determines the energy-minimizing step size and the corresponding root of the linear polynomial filter.
Based on this result, we develop greedy OLS (GOLS), which sequentially applies the OLS solution to construct a polynomial from locally optimal linear factors. We further introduce root-adapted greedy OLS (RAGOLS), which employs cyclic coordinate descent to optimize the polynomial roots. Our numerical results show that, under finite-shot measurement noise, RAGOLS can yield more accurate ground-state energy estimates than the Krylov subspace method with the same measurement budget.

Further exploring the theoretical convergence guarantees of RAGOLS is an interesting direction for future work. In our numerical examples, RAGOLS converges towards the Krylov polynomial, which is mathematically optimal by construction. However, the Krylov subspace method can become numerically ill-conditioned at high polynomial degrees, as the Krylov vectors become increasingly linearly dependent when the generated states approach an eigenstate. In contrast, RAGOLS relies on geodesic gradient descent, in which the energy is reduced according to the energy fluctuations of the current state. This approach may therefore avoid explicit orthogonalization of the Krylov vectors and the need for an arbitrary threshold to discard small eigenvalues of the overlap matrix. Thus, establishing rigorous convergence guarantees for RAGOLS could provide a more streamlined alternative for constructing high-degree Krylov polynomials.

Another important direction is to implement RAGOLS on quantum hardware. 
The resource analysis presented in Appendix~\ref{sec aquisition}, based on our Qrisp implementation, provides an initial assessment of the required circuit resources and suggests that polynomial filtering with moderate degrees may be feasible on early fault-tolerant devices.
Combined with the observed robustness of RAGOLS under finite-shot measurement noise, these results motivate further efforts to implement the method on quantum hardware and develop improved circuit constructions that reduce the implementation overhead. Such efforts could help establish the practical potential of RAGOLS and bring polynomial-filtering approaches closer to achieving a quantum advantage in ground-state energy estimation.

Finally, it would be interesting to further explore the use of the OLS solution in classical ground-state simulation methods. 
Our numerical results demonstrate the potential of combining GOLS with bond-dimension extrapolation to improve the accuracy of MPS-based DMRG simulations for two-dimensional systems.
This motivates investigating how OLS-based polynomial filtering can be integrated with tensor-network methods and whether such combinations can lead to more efficient algorithms for simulating strongly correlated quantum systems. More broadly, exploring how Riemannian geometry can guide the development and improvement of classical ground-state simulation algorithms is a worthwhile direction for future work.

\medskip
\emph{{Code availability.}---} The source code for reproducing all numerical simulations in Qrisp and figures is publicly available at \href{https://github.com/renezander90/OLS}{https://github.com/renezander90/OLS}.

\medskip
\emph{{Acknowledgments.}---} We thank Zo\"{e} Holmes for stimulating feedback which pushed us to advance our comparative analysis.
A.W. and M.G. were supported by the start-up grant of the Nanyang Assistant Professorship awarded to M.G. at the Nanyang Technological University.
M.G., L.X. and N.N. were supported by the start-up grant of the Nanyang Assistant Professorship awarded to N.N. at the Nanyang Technological University. M.P. and R.Z. performed this work in the scope of the European Union’s Horizon Europe Research and Innovation Programme (Grant agreement ID: 101298343).

\bibliographystyle{apsrev4-2}
\bibliography{QITE_DBF_EPFL}

\clearpage
\setcounter{theorem}{0}

\onecolumngrid

\renewcommand\partname{}
\appendix
{\huge \textbf{Appendices}}
\part{}
\parttoc

\newtheorem{propositionA}[theoremA]{Proposition}
\newtheorem{lemmaA}[theoremA]{Lemma}
\newtheorem{definitionA}[theoremA]{Definition}
\newtheorem{corollaryA}[theoremA]{Corollary}
\newtheorem{remarkA}[theoremA]{Remark}

\appendix

\section{Proofs of the optimal line-search solutions}

In this section, we provide proofs of the optimal line search (OLS) solutions for the step size $s$ and the corresponding linear polynomial root $r$. 
We also derive the optimal values of $s$ and $r$ for fidelity maximization, rather than energy minimization. 
These proofs correspond to Propositions~\ref{prop:energy-gain-s}, \ref{prop:energy-OLS-tau} and~\ref{prop:fidelity-gain-s}.

\subsection{OLS solution for the step size $s$} \label{app: energy-gain-s}

We first prove the OLS solution for the step size $s$, as stated in Proposition~\ref{prop:energy-gain-s}. 
Specifically, we show the optimal step size $s$ that minimizes 
the mean energy cost
\begin{equation} \label{app_eq:mean_energy_re}
    E_{\Psi}(s)=\braket{\Psi(s)|H|\Psi(s)},
\end{equation}
where $\ket{\Psi(s)}=e^{s[\Psi,H]}\ket{\Psi}$ is the state generated by the geodesic gradient descent update from a pure state $\ket{\Psi}$.

For the sake of completeness, we restate the proposition below.
To this end, we introduce the first three moments of the Hamiltonian with respect to the state $\ket{\Psi}$:
\begin{align}\label{app_eq:std_moments}
   \begin{split}
       E_\Psi&=\bra\Psi H\ket\Psi\ , \\ \Var &= \bra\Psi H^2\ket\Psi-E_\Psi^2\ , \\
    S_\Psi &=\frac{\bra{\Psi}(H-E_\Psi)^3\ket{\Psi}}{\sqrt{\Var}^3}       \ .
   \end{split} 
\end{align}

\begin{propositionA} [Optimal step size $s$ for geodesic gradient descent update]\label{app_prop:energy-gain-s}
The mean energy cost in Eq.~\eqref{app_eq:mean_energy_re} is given by
\begin{equation}
\begin{split}
    E_{\Psi}(s) 
    = E_{\Psi}+\sqrt{\Var} \left[\frac{S_\Psi}{2}-\sqrt{\frac{S_\Psi^2}{4}+1}\,\sin\left(2s\sqrt{\Var}+\alpha_\Psi\right)\right]\ ,  \label{app_eq: energy-difference-s}
\end{split}
\end{equation}
where $E_\Psi$, $\Var >0$ and $S_\Psi$ are defined in Eq.~\eqref{app_eq:std_moments} and the phase $\alpha_\Psi = \arctan\left(\frac{S_\Psi}{2}\right)$.
The minimum of $E_{\Psi}(s)$ is achieved by the optimal step size,
\begin{align}
    s_{\mathrm{opt}} = \frac{\pi/2-\arctan(\frac{S_\Psi}{2}) +2k\pi}{2\sqrt{V_\Psi}}, \quad k\in \mathbb{Z}\ .
    \label{app_eq: energy-OLS-s}
\end{align}

\end{propositionA}

\begin{proof}
We exploit Lemma~\ref{prop:RGD_linear_polynomial} to explicitly express the mean energy as follows:
\begin{align}
    E_{\Psi}(s)&= \braket{\Psi|\left(a(s)I +b(s)H\right)H\left(a(s)I +b(s)H\right)|\Psi} \nonumber \\ 
    &= a(s)^2E_\Psi + 2a(s)b(s)\bra\Psi H^2\ket\Psi +b(s)^2\bra\Psi H^3\ket\Psi\ \label{app_eq:energy_re} \ ,
\end{align}
where
\begin{align}
        a(s)&=\cos(s\sqrt{\Var})+\frac{E_\Psi\sin(s\sqrt{\Var})}{\sqrt{\Var}} \ ,
        \label{app_eq:a(s)}\\
        b(s)&=-\frac{\sin(s\sqrt{\Var})}{\sqrt{\Var}}\ .
        \label{app_eq:b(s)}
    \end{align}
Using the identities $\bra\Psi H^2\ket\Psi =\Var+E_\Psi^2 $ and $\bra\Psi H^3\ket\Psi = S_\Psi (\Var)^{3/2} +3 E_\Psi \Var + E_\Psi^3\ $, we can express the three terms of Eq.~\eqref{app_eq:energy_re} in terms of the energy, variance and the skewness:
\begin{align}
    a(s)^2E_\Psi &= \frac{E_\Psi^3}{\Var}\sin^2\left(s \sqrt{\Var}\right) +  \frac{E_\Psi^2}{\sqrt{\Var}} \sin
    \left(2s \sqrt{\Var}\right) + E_\Psi\cos^2\left(s \sqrt{\Var}\right)\ ,
\\
     2a(s)b(s)(\Var+E_\Psi^2) &=-\bigg[\frac{\sin\left(2s\sqrt\Var \right)}{\sqrt{\Var}}+\frac{2E_\Psi}{\Var}\sin^2\left(s\sqrt\Var \right)\bigg](\Var+E_\Psi^2)\ ,\\
b(s)^2\bra\Psi H^3\ket\Psi &= \big[S_\Psi \sqrt{\Var}  + 3E_\Psi + \frac{E_\Psi^3}\Var \big]\sin^2\left(s \sqrt{\Var}\right)\ .
\end{align}
Substituting these expressions into Eq.~\eqref{app_eq:energy_re} then yields
\begin{align}
    R_\Psi(s)&:=E_{\Psi}(s)-E_\Psi\\
        &=  -\sqrt\Var\sin\left(2s\sqrt\Var\right)+S_\Psi\sqrt\Var\sin^2\left(s\sqrt\Var\right) \ \\
        &= \sqrt{\Var} \left[\frac{S_\Psi}{2}-\sqrt{\frac{S_\Psi^2}{4}+1}\,\sin\left(2s\sqrt{\Var}+\alpha_\Psi\right)\right]\ ,
\end{align}
where the last equality follows from the trigonometric identities $\sin^2(x)=(1-\cos(2x))/2$ and $A\sin(x)+B\cos(x)=\sqrt{A^2+B^2}\sin(x+\phi)$ with the phase  $\tan(\phi)=\frac{B}{A}$.
Finally, since the minimum is attained exactly when $\sin\left(2s\sqrt{\Var}+\alpha_\Psi\right)=1$, we obtain the OLS solution for $s$ given in Eq.~\eqref{app_eq: energy-OLS-s}.

\end{proof}

\subsection{OLS solution for the linear polynomial root $r$}
\label{sec: OLS-in-tau}

We next prove the OLS solution for the linear polynomial root $r$, as stated in Proposition~\ref{prop:energy-OLS-tau}.
To make the dependence of the mean energy cost on $r$ explicit, we rewrite the energy cost as
\begin{equation}
    E(\r) = \braket{\Psi(\r)|H|\Psi(\r)}\ , \label{app_eq:energy_tau}
\end{equation}
where $\ket{\Psi(\r)}= \frac{(H-\r I)\ket\Psi}{\|(H-\r I)\ket\Psi\|}$.
For clarity, we restate the proposition below.

\begin{propositionA}[Optimal root $\r$ for a linear polynomial]\label{app_prop:energy-OLS-tau}
The mean energy cost in Eq.~\eqref{app_eq:energy_tau} is given by
\begin{equation}\label{app_eq:energy-difference-tau}
      E(\r)=E_\Psi+ \sqrt{V_\Psi}\frac{S_{\Psi}-2t}{1+t^2},
    \end{equation}
    where $t=(\r-E_{\Psi})/\sqrt{V_{\Psi}}$ and $V_{\Psi}>0$. The minimum of $E(\r)$ is attained at the optimal root 
    \begin{align}
    \begin{split}
        \r_\mathrm{opt}
        =E_\Psi+\frac{\sqrt{V_\Psi}}{2}\Bigl(S_\Psi+\sqrt{S_\Psi^2+4}\Bigr) \ .
        \label{app_eq:tau OLS EVS definition}
        \end{split}
    \end{align}
\end{propositionA}

\begin{proof}
The mean energy cost $E(r)$ in Eq.~\eqref{app_eq:energy_tau} can be explicitly expressed as
\begin{align}
    E(r) - E_\Psi = \langle \Psi(r) \vert{} (H - E_\Psi I) \vert{} \Psi(r) \rangle = \frac{\langle \Psi \vert{} (H - rI)(H - E_\Psi I)(H - rI) \vert{} \Psi \rangle}{\Vert{}(H - rI)\vert{}\Psi\rangle\Vert{}^2}\ .
\end{align}
To simplify this expression further, we introduce the standardized Hamiltonian operator
\begin{align}
    X = \frac{H - E_\Psi I}{\sqrt{V_\Psi}} \ ,
    \label{x def}
\end{align}
which has zero mean $\langle \Psi \vert{} X \vert{} \Psi \rangle = 0$, unit variance $\langle \Psi \vert{} X^2 \vert{} \Psi \rangle = 1$ and skewness equal to its third moment, $\langle \Psi \vert{} X^3 \vert{} \Psi \rangle = S_\Psi$.
Note that we here consider $V_{\Psi}>0$.
With this definition, the linear polynomial operator can be rewritten as
\begin{align}
    H - rI = (H - E_\Psi I) - (r - E_\Psi)I = \sqrt{V_\Psi}(X - tI)\ ,
    \label{standard filter}
\end{align}
where $t = (r - E_\Psi)/\sqrt{V_\Psi}$.
Since the normalization factor is given by
\begin{align}
    \Vert{}(H - rI)\vert{}\Psi\rangle\Vert{}^2 = V_\Psi \langle \Psi \vert{} (X - tI)^2 \vert{} \Psi \rangle = V_\Psi \left( \langle X^2 \rangle - 2t \langle X \rangle + t^2 \right) = V_\Psi (1 + t^2)\ ,
\end{align}
we obtain
\begin{align}
    E(r) - E_\Psi = \frac{V_\Psi^{3/2} \langle \Psi \vert{} (X - tI)^2 X \vert{} \Psi \rangle}{V_\Psi (1 + t^2)} = \sqrt{V_\Psi} \frac{\langle \Psi \vert{} (X^3 - 2t X^2 + t^2 X) \vert{} \Psi \rangle}{1 + t^2}\ .
\end{align}
Consequently, substituting the values of the moments of $X$ into the above expression gives Eq.~\eqref{app_eq:energy-difference-tau}.

We now proceed to prove the optimality of $\r_\mathrm{opt}$. 
From Eq.~\eqref{app_eq:energy-difference-tau}, minimizing $E(r)$ is equivalent to minimizing $f(t)=(S_\Psi-2t)/(1+t^2)$. 
Then, differentiating $f(t)$ gives
\begin{equation}
f'(t)=\frac{2(t^2-S_\Psi t-1)}{(1+t^2)^2} \ .    
\end{equation}
Thus, the stationary points are given by $t_\pm=(S_\Psi\pm\sqrt{S_\Psi^2+4})/2$. 
Indeed, the point $t_+=(S_\Psi+\sqrt{S_\Psi^2+4})/2$ gives the global minimum, since its function value is $f(t_{+})=(S_\Psi-\sqrt{S_\Psi^2+4})/2<0$, whereas $f(t)\to0$ as $t\to\pm\infty$, and the other stationary point is a maximum, i.e., $f(t_{-})=(S_\Psi+\sqrt{S_\Psi^2+4})/2>0$.
Therefore, by substituting $t_+$ into $t=(r-E_\Psi)/\sqrt{V_\Psi}$, we obtain the optimal linear polynomial root in Eq.~\eqref{app_eq:tau OLS EVS definition}.

\end{proof}

\subsection{Optimal step size $s$ and optimal linear polynomial root $r$ for Fidelity maximization}
\label{sec:proof_fidelity_maximization}

Lastly, to clarify the distinction between minimizing the mean energy cost and maximizing the fidelity, we provide the optimal values of $s$ and $r$ for fidelity maximization, as shown in Proposition~\ref{prop:fidelity-gain-s}.
Here, we define 
\begin{align}
    F_{\Psi}(s) &:=|\braket{\lambda_{0}| \Psi(s) }|^2 \ , \label{app_eq:fid_s} \\
    F_{\Psi}(r) &:=|\braket{\lambda_{0}| \Psi(r) }|^2 \ , \label{app_eq:fid_r} 
\end{align}
where $|\lambda_{0}\rangle$ is the ground state of $H$ and $F_{\Psi}= F_{\Psi}(0)=|\braket{\lambda_{0}| \Psi }|^2$ with the state $\ket{\Psi}$.
We recall that $\ket{\Psi(s)}=e^{s[\Psi,H]}\ket{\Psi}$ and $\ket{\Psi(\r)}= \frac{(H-\r I)\ket\Psi}{\|(H-\r I)\ket\Psi\|}$.
For completeness, we state the proposition again below.

\begin{propositionA}[Optimal step size $s$ and linear polynomial root $r$ for fidelity maximization via geodesic gradient descent update]\label{app_prop:fidelity-gain-s}
    The fidelity between the ground state $\ket{\lambda_0}$ and the state obtained after the geodesic gradient descent update in Eq.~\eqref{eq:gradient_update}, as shown in Eq.~\eqref{app_eq:fid_s}, is given by
  \begin{align}
    F_{\Psi}(s)=\left[1+\frac{(E_{\Psi}-\lambda_0)^2}{\Var}\right]\sin^2\left(s\sqrt{\Var}+\theta_\Psi\right)F_\Psi\ .
    \label{app_eq:1 step fidelity}
    \end{align}  

    Consequently, the optimal step size for $s$ and the corresponding polynomial root $\r$ are, respectively, given by
    \begin{align}\label{app_eq:sopt_fidelity}
    s_{\mathrm{opt}}^{(F)} &= \frac{(2l+1)\pi-2\theta_\Psi}{2\sqrt\Var},\quad l\in\mathbb Z\ , \\
    \r_{\mathrm{opt}}^{(F)} &=E_{\Psi} + \frac{V_{\Psi}}{E_{\Psi}-\lambda_0}\ ,
\end{align}
where $\lambda_{0}$ is the ground-state energy and the angle $\theta_\Psi\in [0,\frac{\pi}{2}]$ satisfies $\tan{\theta_\Psi}=\frac{\sqrt{\Var}}{E_\Psi-\lambda_0}$.
\end{propositionA}

\begin{proof}
We first derive the optimal step size $s$ for fidelity maximization.
Using the explicit expressions for $a(s)$ and $b(s)$ given in Eqs.~\eqref{eq:a(s)} and~\eqref{eq:b(s)}, we obtain
\begin{align}
   F_{\Psi}(s)
   &= |a(s)\langle\lambda_0|\Psi\rangle+b(s)\langle\lambda_0|H|\Psi\rangle|^2\\
    &= \left(a(s) +\lambda_0b(s)\right)^2 F_\Psi \\
    &= \left( 
     \cos(s \sqrt{\Var})+\frac{ E_\Psi-\lambda_{0}}{\sqrt{\Var}}\sin(s \sqrt{\Var})\right)^2 F_\Psi 
    \ .
\end{align}
This can be hence rewritten as
\begin{align}
    F_{\Psi}(s)=\left[1+\frac{(E_\Psi-\lambda_{0})^2}{\Var}\right]\sin^2\left(s\sqrt{\Var}+\theta_\Psi\right)F_\Psi\ ,
    \end{align}
where $\theta_\Psi\in [0,\frac{\pi}{2}]$ and satisfies $\tan{\theta_\Psi}=\frac{\sqrt\Var}{E_\Psi-\lambda_{0}}$.
Consequently, the fidelity is maximized when $\sin^2\left(s\sqrt{\Var}+\theta_\Psi\right)=1$, which gives the optimal step size in Eq.~\eqref{app_eq:sopt_fidelity}.
We note that the corresponding maximum fidelity is given by $F_{\Psi}(s_{\mathrm{opt}}^{(F)})=\left[1+\frac{(E_\Psi-\lambda_{0})^2}{\Var}\right]F_\Psi$.

We next derive the optimal linear polynomial root $r$ for fidelity maximization.
The fidelity $F_{\Psi}(r)$ can be written as
\begin{align}
        F_{\Psi}(r)&=\frac{|\bra{\lambda_0}(H-r I)\ket\Psi|^2}{\|(H-r I)\ket\Psi\|^2}\\
        &=\frac{(\lambda_0-r)^2}{\braket{\Psi|H^2|\Psi}-2E_{\Psi}r + r^2 }F_\Psi \\
        &= \frac{(\lambda_0-r)^2}{V_{\Psi} + (E_{\Psi}- r)^2 }F_\Psi \ .
\end{align}
By taking the derivative with respect to $r$, we obtain
\begin{equation}
    F'_{\Psi}(r) = \frac{2(r-\lambda_0) [V_{\Psi} + (E_{\Psi}-\lambda_0)(E_{\Psi}-r)] }{\left(V_{\Psi} + (E_{\Psi}- r)^2\right)^2}       F_\Psi \ .
\end{equation}
Thus, the stationary points satisfy
\begin{equation}
    (r-\lambda_0) [V_{\Psi} + (E_{\Psi}-\lambda_0)(E_{\Psi}-r)] = 0 \ .
\end{equation}
Solving this equation gives $r=\lambda_0$ and $$r=E_{\Psi} + \frac{V_{\Psi}}{E_{\Psi}-\lambda_0}.$$
Since $F_\Psi(r)$ is continuous and $F_\Psi(r)\to F_\Psi$ as $r\to\pm\infty$, its
global maximum is attained at a stationary point.
At the first stationary point, $r=\lambda_0$, the fidelity is zero and so this corresponds to a minimum. 
Consequently, the second stationary point yields the global maximum, which completes the proof.
\end{proof}

\section{Proof of real roots for Krylov polynomials}
\label{sec:proof-real_roots}

We show that the polynomial filters associated with the Krylov subspace method, which we refer to as Krylov polynomials, have only real roots.
This result allows us to compare their roots with those of the polynomials for GOLS and RAGOLS, which also have only real roots.

Recall that an arbitrary state in the Krylov subspace $\mathcal{K}_{K+1}(H,\ket{\Psi_0})$ can be expressed as
\begin{equation}
    \ket{\psi}=\sum_{j=0}^{K}a_j \ket{\phi_j}=\sum_{j=0}^{K}a_jH^{j}\ket{\Psi_{0}}=P_{a}(H) \ket{\Psi_{0}} \ ,
\end{equation}
where $\ket{\phi_j}=H^j\ket{\Psi_0}$ and $P_{a}(H):= \sum_{j=0}^{K}a_jH^{j}$ is a polynomial in $H$ of degree at most $K$, with coefficients specified by the vector $\mathbf{a}$. 
The Krylov subspace method then determines the coefficients $\mathbf{a}$ by solving the generalized eigenvalue problem,
\begin{align}
    \textbf{H}\mathbf{a}\ =\tilde\lambda \textbf{S}\mathbf{a}\ ,
\label{app_eq generalized eigenvalue}\end{align}
where $\textbf{S}$ and $\textbf{H}$ denote the overlap matrix and the projected Hamiltonian matrix, respectively.
Here, their matrix elements are defined by 
\begin{align}
    \textbf{S}_{ij}=\bra{\phi_i}\phi_j\rangle=\bra{\Psi_0}H^{i+j}\ket{\Psi_0} \ ,
\end{align}
\begin{align}
    \textbf{H}_{ij}=\bra{\phi_i}H\ket{\phi_j}=\bra{\Psi_0}H^{i+j+1}\ket{\Psi_0} 
\end{align}
for $i,j=0,\dots,K$.
In what follows, we establish that the polynomial $P_{a}(H)$, whose coefficients are given by a generalized eigenvector $\mathbf{a}$, has only real roots.

We first remark that the generalized eigenvalue problem in Eq.~\eqref{app_eq generalized eigenvalue} can be recast as a standard eigenvalue problem.
Since expectation
values of the Hermitian operators $H^{n}$ are real, both $\textbf{S}$ and $\textbf{H}$ are real and symmetric.
Moreover, $\textbf{S}$ is positive
definite, assuming that the states $\ket{\phi_j}$ are linearly independent.
Therefore, the generalized eigenvalue problem in Eq.~\eqref{app_eq generalized eigenvalue} is equivalent to the eigenvalue problem of the real symmetric matrix,
$\textbf{S}^{-1/2}\textbf{H}\textbf{S}^{-1/2}$.
Note that this matrix is precisely the matrix representation of the subspace Hamiltonian $\tilde H=\Pi H\Pi$, where $\Pi$ denotes the orthogonal projector onto the Krylov subspace.
Consequently, the generalized
eigenvalues $\tilde\lambda_0,\dots,\tilde\lambda_K$ are real, and the eigenvectors
$\mathbf{a}^{(k)}=(a^{(k)}_{0},\ldots,a^{(k)}_{K})^{T}$, satisfying
$\textbf{H}\mathbf{a}^{(k)}=\tilde\lambda_{k}\textbf{S}\mathbf{a}^{(k)}$, can be chosen real and
normalized as ${\mathbf{a}^{(j)}}^{T}\textbf{S}\mathbf{a}^{(k)}=\delta_{jk}$.

Next, we show that these generalized eigenvectors determine an orthonormal eigenbasis of the subspace Hamiltonian $\tilde H$.
In particular, the states constructed from $\mathbf{a}^{(k)}$ are given by
\begin{equation}
    \ket{\xi_{k}} := \sum_{j=0}^{K}a_j^{(k)}H^{j}\ket{\Psi_{0}} = p^{(k)}(H)\ket{\Psi_{0}}
\end{equation}
with $p^{(k)}(H)= \sum_{j=0}^{K}a_j^{(k)}H^{j}$.
Indeed, these states form an orthonormal basis of the Krylov subspace, as can be seen from
\begin{equation}
\begin{split}
    \braket{\xi_{j}|\xi_{k}} &= \sum_{i,l} a_i^{(j)}a_l^{(k)} \braket{\Psi_{0}| H^{i+l}|\Psi_{0}} \\
    &= {\mathbf{a}^{(j)}}^{T} \textbf{S} \mathbf{a}^{(k)} \\
    &= \delta_{jk}\ .
\end{split}
\end{equation}
In addition, the $i$-th row of $\textbf{H}\mathbf{a}^{(k)}=\tilde\lambda_k\textbf{S}\mathbf{a}^{(k)}$ gives $\sum_j\bra{\phi_i}H\ket{\phi_j}a^{(k)}_j=\tilde\lambda_k\sum_j\braket{\phi_i|\phi_j}a^{(k)}_j$, leading to
\begin{equation}
    \bra{\phi_i}(H-\tilde\lambda_k I)\ket{\xi_k}=0\ .
\end{equation}
Since this holds for all $i=0,\ldots,K$, the vector
$(H-\tilde\lambda_k I)\ket{\xi_k}$ is orthogonal to the Krylov subspace. Hence, $\Pi(H-\tilde\lambda_k I)\ket{\xi_k}=0$ and, accordingly, we obtain
\begin{equation}
    \tilde H\ket{\xi_k}=\tilde\lambda_k\ket{\xi_k} \ ,
\end{equation}
where we use $\Pi\ket{\xi_k}=\ket{\xi_k}$.
Thus, the states $\ket{\xi_k}$ are eigenvectors of the subspace Hamiltonian $\tilde H$ with eigenvalues $\tilde\lambda_k$.

We also note that, for every $1\leq i\leq K$, the state
$H^{i-1}\ket{\Psi_0}$ belongs to the Krylov subspace. Therefore, $\tilde H H^{i-1}\ket{\Psi_0}
    =\Pi H^i\ket{\Psi_0}
    =H^i\ket{\Psi_0}$,
where the last equality follows because $H^i\ket{\Psi_0}$ also belongs to the Krylov subspace. By induction, this gives $\tilde H^i\ket{\Psi_0}
    =H^i\ket{\Psi_0}$ for $0\leq i\leq K$.
As a result, for any polynomial $p$ of degree at most $K$, we have
\begin{equation}
    p(H)\ket{\Psi_0}
    =p(\tilde H)\ket{\Psi_0} \ .
    \label{app_eq polynomial projected Hamiltonian}
\end{equation}

We are now in a good position to establish the roots of the Krylov polynomials. 
Expanding the initial state in the orthonormal basis $\{\ket{\xi_j}\}_{j=0}^{K}$, we obtain
\begin{equation}
    \ket{\Psi_0}
    =\sum_{j=0}^{K}\alpha_j\ket{\xi_j},
    \qquad
    \alpha_j=\braket{\xi_j|\Psi_0} \ .
\end{equation}
Substituting this expansion into Eq.~\eqref{app_eq polynomial projected Hamiltonian} gives
\begin{align}
    p^{(k)}(H)\ket{\Psi_0}
    &=p^{(k)}(\tilde H)\ket{\Psi_0}\\
    &=\sum_{j=0}^{K}\alpha_j
      p^{(k)}(\tilde\lambda_j)\ket{\xi_j} \ .
\end{align}
By definition, we have $p^{(k)}(H)\ket{\Psi_0}=\ket{\xi_k}$. 
At the same time, $\{\ket{\xi_j}\}_{j=0}^{K}$ are linearly independent and hence the coefficients in this expansion must satisfy
\begin{equation}
    \alpha_j p^{(k)}(\tilde\lambda_j)=\delta_{jk} \ .
    \label{app_eq filter condition}
\end{equation}
Setting $j=k$ shows that $\alpha_k\neq0$ and
$p^{(k)}(\tilde\lambda_k)\neq0$ for every $k$. Moreover, for $j\neq k$, the above condition implies that $p^{(k)}(\tilde\lambda_j)=0$.
Furthermore, the generalized eigenvalues are necessarily nondegenerate. To see this, suppose that $\tilde\lambda_j=\tilde\lambda_k$ for some $j\neq k$. Then $p^{(k)}(\tilde\lambda_j)=p^{(k)}(\tilde\lambda_k)$, which contradicts the conditions $p^{(k)}(\tilde\lambda_j)=0$ and $p^{(k)}(\tilde\lambda_k)\neq0$ established above.

This suggests that $p^{(k)}$ is a nonzero polynomial of degree at most $K$ that vanishes at the $K$ distinct points
$\{\tilde\lambda_j\}_{j\neq k}$.
Its degree must therefore be exactly $K$, and it admits the factorization
\begin{equation}
    p^{(k)}(x)
    =a_K^{(k)}\prod_{j\neq k}(x-\tilde\lambda_j) \ ,
    \label{app_eq product form}
\end{equation}
where $a_K^{(k)}\neq0$ is its leading coefficient.
Since all generalized eigenvalues $\tilde\lambda_j$ are real, all roots of $p^{(k)}$ are real and simple. 
In particular, labeling the generalized eigenvalues in ascending order, the polynomial associated with the ground-state estimate $\tilde\lambda_0$ takes the form,
\begin{equation}
    p^{(0)}(x)
    =a_K^{(0)}\prod_{j=1}^{K}(x-\tilde\lambda_j) \ ,
\end{equation}
with roots given by the remaining generalized eigenvalues
$\tilde\lambda_1,\ldots,\tilde\lambda_K$, all of which are real.
This completes the proof that the Krylov polynomials have only real roots.

We remark that the above proof assumes that the states $\{\ket{\phi_{j}}\}$ are linearly independent, so that the overlap matrix $\mathbf S$ is positive definite. If they are linearly dependent, this proof does not directly apply, since $\mathbf S^{-1/2}$ is not well-defined. 
Consequently, the proof does not directly extend to approaches that address linear dependence through numerical regularization or truncation.
A separate analysis is therefore required to establish the result in this case, which we leave for future work.

\section{Polynomial filter construction via Krylov subspace methods and GOLS in practice}

In this section, we provide additional details on the implementation of the Krylov subspace method, GOLS, and RAGOLS. Specifically, we describe how we estimate Hamiltonian moments using block-encoding, following the approach proposed in Ref.~\cite{Kirby_2023}.
We then explain how we address the numerical instabilities that arise in the implementation.
Finally, we provide further details on polynomial filter construction using these methods, where the method in Ref.~\cite{Kirby_2023} is employed as a subroutine.

\subsection{Estimation of Hamiltonian moments via block-encoding}
\label{sec aquisition}

We provide an overview on the block-encoding approach to estimating Hamiltonian moments, as proposed in Ref.~\cite{Kirby_2023}.

Consider a block-encoding unitary $U$ of the Hamiltonian $H$.
Specifically, suppose that the Hamiltonian is decomposed into a sum of $T$ Pauli operators $\mathcal{P}_i$:
\begin{align}
    H=\sum_{i=0}^{T-1} \alpha_i \mathcal{P}_i\ , 
    \label{eq H pauli decomposition}
\end{align}
where the real coefficients $\alpha_i$ satisfy $\sum_{i=0}^{T-1}|\alpha_i|
=\sum_{i=0}^{T-1}\alpha_i
=1$.
In case the original coefficients $\tilde\alpha_i$ are unnormalized, we obtain the normalized coefficients by setting $\alpha_i=|\tilde\alpha_i|/\sum_{i=0}^{T-1}|\tilde\alpha_i|$.
Note that any negative signs in the original coefficients are absorbed into the corresponding Pauli operators.
Then, the block-encoding unitary and the corresponding block-encoding state are defined as 
\begin{align}
    U=\sum_{i=0}^{T-1} |i\rangle\langle i|\otimes \mathcal{P}_i
\end{align}
and
\begin{align}
    \ket G=\sum_{i=0}^{T-1} \sqrt{\alpha_i}|i\rangle\ ,
\end{align}
respectively.
With these definitions, $U$ and $\ket{G}$ satisfy
\begin{align}
    (\bra{G}\otimes\mathbb I_D)U(\ket{G}\otimes\mathbb I_D)=H\ ,
\end{align}
and thus provide a block-encoding of the $D$-dimensional Hamiltonian $H$ .

Furthermore, Lemma 1 of Ref.~\cite{Kirby_2023} shows that the block-encoding enables the construction of a quantum circuit that block-encodes the Chebyshev polynomial $T_k(H)$, which is defined recursively by $T_0(H)=1$, $T_1(H) = H$, and, for $k\ge 1$,
\begin{align}
    T_{k+1}(H)=2 H T_k(H) - T_{k-1}(H)\ .
\end{align}
The circuit construction is straightforward. By defining 
\begin{align}
    R = (2\ket{G}\bra{G}-\mathbb I_{\dim(G)}) \otimes\mathbb I_D\ ,
\end{align}
the desired Chebyshev polynomial can be obtained through the following sequence of interleaved applications of $R$ and $U$, i.e., 
\begin{align}
    (\bra{G}\otimes\mathbb I_D)(RU)^k(\ket{G}\otimes\mathbb I_D)=T_k(H)\ .
\end{align}
Fig.~\ref{fig Kirby circuits resources}(a) and~\ref{fig Kirby circuits resources}(b) show the corresponding circuit.
The expectation value of the $k$-th Chebyshev polynomial is then given by
\begin{align}
    \mathbf{T}_k = \langle \Psi_{0}| T_{k}(H)|\Psi_{0}\rangle\ .
    \label{eq tk}
\end{align}

We can also obtain the Chebyshev moments using the same circuits. To this end, we define, for $i,j=0,\ldots,K$ and $r\in \mathbb N_0$, 
\begin{align} \label{app_eq:cheb_basis}
    \mathbf H_{ij}^{(r)} = \langle \Psi_{0}| T_i(H)T_r(H)T_j(H)|\Psi_{0}\rangle 
     \ .
\end{align}
Using the product identity for Chebyshev polynomials, $T_i(H)T_j(H)=\frac 12(T_{i+j}+T_{|i-j|})$, we obtain
\begin{equation}
\begin{split}
    \mathbf H_{ij}^{(r)} = \frac 14\Big(&
    \mathbf{T}_{i+j+r}+\mathbf{T}_{|i+j-r|}+\mathbf{T}_{|i-j+r|}+\mathbf{T}_{|i-j-r|}\Big)\ .
\end{split}
\end{equation}
Thus, by performing the circuit measurements for the required polynomial degrees, we can reconstruct the matrix $\mathbf H_{ij}^{(r)}$ from the expectation values of Chebyshev polynomials $\mathbf{T}_k $.

Throughout this work, we implement this method using Qrisp~\cite{seidel2024qrisp,petric2026blockencodings};
Fig.~\ref{fig Kirby circuits resources}(c) shows the gate counts and circuit depth required for the evaluation of the Chebyshev expectation values. The block-encoding unitary $U$ is implemented using the unary iterator approach based on balanced binary trees from Ref.~\cite{Khattar2025riseofconditionally}.

\subsection{Whitening and thresholding for numerical stability} \label{sec:whitening}

We next discuss practical approaches for addressing numerical instabilities in the Krylov subspace method and GOLS.
In the Krylov subspace method, the Krylov vectors become increasingly linearly dependent as $D$ grows; as a result, the overlap matrix $\mathbf S$ becomes severely ill-conditioned.
GOLS and RAGOLS can also exhibit numerical instabilities due to divisions by estimated quantities, as shown in Eq.~\eqref{eq:moment_comp} of the main text and Eqs.~(\ref{Ek from tk}-\ref{Sk from tk}) in Appendix~\ref{sec:gols_supp}.
Furthermore, both approaches are affected by finite-shot measurement noise, which can significantly distort the smallest eigenvalues of the estimated matrices and potentially make them negative.

To address these issues, we apply the following procedure to the estimated matrices of dimension $D$, employing the same
relative cutoff $\bar{\lambda}\in(0,1)$ for both methods:
\begin{enumerate}
  \item \emph{Symmetrization:} Replace each matrix $\mathbf A$ by its Hermitian part, $\mathbf A\mapsto\tfrac12(\mathbf A+\mathbf A^\dagger)$ for
        $\mathbf A\in\{\mathbf S,\mathbf H^{(1)},\mathbf H^{(2)},\mathbf H^{(3)}\}$.
  \item \emph{Eigendecomposition:} Diagonalize the symmetrized overlap matrix as $\mathbf S=\mathbf U\operatorname{diag}(s_1,\dots,s_D)\,\mathbf U^\dagger$.
  \item \emph{Thresholding:} Retain only the eigenpairs satisfying
        $s_j\ge\bar{\lambda}\,s_{\max}$, and collect the corresponding eigenvectors in
        $\mathbf U_{\bar{\lambda}}\in\mathbb C^{D\times D_{\bar{\lambda}}}$ and eigenvalues in
        $\boldsymbol\Sigma_{\bar{\lambda}}=\operatorname{diag}(s_j)_{\text{retained}}$. 
        Since $\mathbf S_{00}=\mathbf{T}_0=1$, we have $s_{\max}\ge1$ to ensure that the
        threshold is strictly positive.
        Thus, all negative and near-zero eigenvalues
        are discarded, while at least one eigenpair is retained. The retained dimension
        satisfies $1\le D_{\bar{\lambda}}\le D$ and depends on the estimated data.
   \item \emph{Whitening:} Construct the whitening matrix $\mathbf W$, the transformed
        matrices $\tilde{\mathbf H}^{(r)}$, and the projector $\mathbf P$ as
        \begin{equation}\label{eq:whitening}
          \mathbf W=\mathbf U_{\bar{\lambda}}\boldsymbol\Sigma_{\bar{\lambda}}^{-1/2},\qquad
          \tilde{\mathbf H}^{(r)}=\mathbf W^\dagger\mathbf H^{(r)}\mathbf W,\qquad
          \mathbf P=\mathbf U_{\bar{\lambda}}\mathbf U_{\bar{\lambda}}^\dagger\ .
        \end{equation}
\end{enumerate}

By construction $\mathbf W^\dagger\mathbf S\mathbf W=\mathbf I_{D_{\bar{\lambda}}}$.
Thus, the vectors $|\chi_m\rangle=\sum_iW_{im}|\phi_i\rangle$ form an orthonormal set, and the retained part of $\mathbf S$ has a condition number no greater than $\bar{\lambda}^{-1}$. 
Coefficient vectors are mapped to the whitened coordinates according to  $\mathbf b=\boldsymbol\Sigma_{\bar{\lambda}}^{1/2}\mathbf U_{\bar{\lambda}}^\dagger\mathbf a$ and
mapped back according to $\mathbf a=\mathbf W\mathbf b$. 
The composition of these two maps is denoted by the projector $\mathbf P$.

Whitening and thresholding serve distinct purposes. Whitening is an exact change of basis and, when no eigenpairs are discarded (i.e., $D_{\bar{\lambda}}=D$), does not alter either estimator.
On the other hand, regularization is introduced solely through thresholding, which restricts both estimators to the subspace $\mathrm{im}(\mathbf U_{\bar{\lambda}})$ spanned by the well-conditioned directions of $\mathbf S$.
This spectral-truncation regularization is analogous to truncated singular value decomposition: it introduces bias in exchange for improved stability against statistical noise.
For exact moments and linearly independent Krylov vectors, $\mathbf S$ is positive definite. In this case, no eigenpairs are discarded when $\bar{\lambda}<s_{\min}/s_{\max}$.
Unless stated otherwise, we use $\bar{\lambda}=10^{-2}$ throughout this work.

\subsection{Krylov subspace methods} \label{app:krylov_sup}

We describe the implementation of the Krylov subspace method on quantum computers, following the approach proposed in Ref.~\cite{Kirby_2023}.
As shown in Appendix~\ref{sec aquisition}, the projected Hamiltonian matrix $\textbf{H}$ and the overlap matrix $\textbf{S}$ are represented in the Chebyshev polynomial basis. Accordingly, using the expression in Eq.~\eqref{app_eq:cheb_basis}, the generalized eigenvalue problem can be rewritten as
\begin{align}
    \mathbf{H}^{(1)}\mathbf{a} = \lambda \mathbf{H}^{(0)}\mathbf{a} \ ,
    \label{eq: GEP}
\end{align}
where $\mathbf{a}\in\mathbb{R}^{K+1}$ is the coefficient vector and $\lambda$ is the corresponding generalized eigenvalue. The associated Krylov polynomial is then given by
\begin{align}
    P_K(H) = \sum_{k=0}^K a_k T_k(H)\ .
\end{align}

Note that, since the Chebyshev polynomials and the monomials of degree at most $K$ span the same polynomial space, the states $T_j(H)|\Psi_0\rangle$ span the same Krylov subspace as the states $H^j|\Psi_{0}\rangle$.
Therefore, the generalized eigenvalue problem above has the same structure as that in the monomial formulation and can be solved using the same procedure.
In the absence of thresholding, i.e., $D_{\bar{\lambda}}=D$, the two formulations yield identical eigenvalues and corresponding physical eigenstates for exact matrix elements. When thresholding is applied, however, the results can differ because the retained subspace $\mathrm{im}(\mathbf U_{\bar{\lambda}})$ depends on the choice of polynomial basis.

As shown in Appendix~\ref{sec:proof-real_roots}, we can transform the generalized eigenvalue problem into a standard eigenvalue problem using the whitening transformation defined in Eq.~\eqref{eq:whitening}. 
Specifically, restricting the generalized eigenvalue problem to coefficient vectors of the form $\mathbf a=\mathbf W\mathbf b$ yields the standard eigenvalue problem of dimension $D_{\bar{\lambda}}$:
\begin{equation}\label{eq:kmm}
  \tilde{\mathbf H}^{(1)}\mathbf b=E\,\mathbf b \ .
\end{equation}
The ground-state energy is then estimated as 
$E_{}=\lambda_{\min}(\tilde{\mathbf H}^{(1)})$, which is the minimum of the
Rayleigh quotient
$\mathbf a^\dagger\mathbf H^{(1)}\mathbf a/\mathbf a^\dagger\mathbf H^{(0)}\mathbf a$ over
$\mathbf a\in\mathrm{im}(\mathbf U_{\bar{\lambda}})\setminus\{0\}$. 
Let $\mathbf b_{\min}$ denote the normalized eigenvector corresponding to the smallest eigenvalue.
Setting $\mathbf a=\mathbf W\mathbf b_{\min}$, we obtain the Krylov polynomial $P_K(x) = \sum_{k=0}^K a_k T_k(x)$ associated with the ground-state energy estimate, and the corresponding approximate ground state $P_K(H)\ket{\Psi_0}$.

In practice, the choice of the cutoff parameter plays an important role in determining the accuracy of the method.
Ref.~\cite{Kirby_2023} provides analytical upper bounds on the sample complexity sufficient to achieve a prescribed accuracy. However, estimating each Chebyshev expectation value $\mathbf{T}_k$ may require a large number of circuit repetitions, potentially exceeding what is feasible with current experimental capabilities. Moreover, the cutoff parameter used for regularization can substantially affect the accuracy of the resulting Krylov polynomial approximation.

\subsection{GOLS} \label{sec:gols_supp}

In what follows, we detail the implementation of GOLS, using the method proposed in Ref.~\cite{Kirby_2023} for the estimation of Hamiltonian moments. 
Specifically, we address two aspects: (i) how to compute the first three moments from the expectation values of Chebyshev polynomials in Eq.~\eqref{eq tk}, and (ii) how to update the coefficient vector from $\mathbf {a}^{(k)}\in \mathbb{R}^{k+1}$, corresponding to a degree-$k$ polynomial, to $\mathbf {a}^{(k+1)}\in \mathbb{R}^{k+2}$, corresponding to a degree-($k+1$) polynomial in the Chebyshev basis.
We here denote the GOLS polynomial of at most degree $k$ by
\begin{align}
    P_k(H)= \sum_{j=0}^k a_{j}^{(k)} T_{j}(H) \ .
\end{align}
Note that the implementation details presented here also apply to RAGOLS.

We first show how to estimate the mean energy $E_{k}$, variance $V_{k}$ and skewness $S_{k}$ from the Chebyshev moment matrices $\mathbf{H}^{(r)}$ for $r=0,1,2,3$ in Eq.~\eqref{app_eq:cheb_basis}. 
Here, we denote the normalized state obtained using a degree-$k$ polynomial by
\begin{equation}
    \ket{\Psi_k} = \frac{P_k(H)\ket{\Psi_{0}}}{\|P_k(H)\ket{\Psi_{0}}\|} \ ,
\end{equation}
where $\ket{\Psi_{0}}$ is the initial state.
We also define the coefficient vector $\mathbf{a}=(a_{0}^{(k)},\ldots, a_{k}^{(k)}, 0, \ldots 0)^{T}$ for $k\le K$.

The mean energy can then be expressed as
\begin{align}
  E_k &=  \langle \Psi_k|H|\Psi_k\rangle \\
  &= \langle \Psi_k|T_{1}(H)|\Psi_k\rangle \\
  &=\frac{ \mathbf{a}^\dagger \mathbf{H}^{(1)}\mathbf{a} }{ \mathbf{a}^\dagger \mathbf{H}^{(0)}\mathbf{a} }\ .
  \label{Ek from tk}
\end{align}
Similarly, the variance can be reduced to 
\begin{align}
  V_k &= \braket{\Psi_{k}|H^2|\Psi_{k}}-E_{k}^{2} \\
  &=\frac{1}{2}  
  \left(\frac{ \mathbf{a}^\dagger \mathbf{H}^{(2)}\mathbf{a} }{\mathbf{a}^\dagger \mathbf{H}^{(0)}\mathbf{a}} +1\right)-E_k^2\ ,
    \label{Vk from tk}
\end{align}
where we exploit the identity $H^2 = \frac 12 T_2(H) +\frac12$.
Finally, using $H^{3}=(T_3(H)+3T_1(H))/4$, the skewness is given by
\begin{align}
    S_k &= \frac{\braket{\Psi_{k}|(H-E_{k})^3|\Psi_{k}}}{V_{k}^{3/2}} \\
    &=\frac{1}{4V_k^{3/2}}\left(
    \frac{\mathbf{a}^\dagger \mathbf{H}^{(3)}\mathbf{a} }{\mathbf{a}^\dagger \mathbf{H}^{(0)}\mathbf{a}}
    -6E_k\frac{ \mathbf{a}^\dagger \mathbf{H}^{(2)}\mathbf{a} }{\mathbf{a}^\dagger \mathbf{H}^{(0)}\mathbf{a}}
    +3(1+4E_k^2)\frac{  \mathbf{a}^\dagger \mathbf{H}^{(1)}\mathbf{a}}{\mathbf{a}^\dagger \mathbf{H}^{(0)}\mathbf{a}}-6E_k   
    \right) -\left(\frac{E_k} {\sqrt{V_k}}\right)^3\ .
    \label{Sk from tk}
    \end{align}
Thus, Eqs.~(\ref{Ek from tk}-\ref{Sk from tk}) show that the first three moments required for GOLS can be computed from the Chebyshev moment matrices, as is also required for the Krylov subspace method in Appendix~\ref{app:krylov_sup}.

\medskip
We next discuss how to obtain the updated coefficient vector $\mathbf {a}^{(k+1)}$ from $\mathbf {a}^{(k)}$ using GOLS.
The OLS solution determines the optimal root $r_k$ of the linear polynomial, as shown in Eq.~\eqref{tau OLS EVS definition}:
\begin{align}
    r_k = \text{OLS}_{r}(E_k,V_k,S_k)\ .
\end{align}
The polynomial of degree-($k+1$) is then given by
\begin{align}
 P_{k+1}(H)=(H-r_k I)P_k(H) \ .
\end{align}
To obtain the updated coefficients $a_j^{(k+1)}$, we use the Chebyshev identities
\begin{align}
    HT_j(H)=\frac{1}{2} (T_{j+1}(H)+T_{j-1}(H))
\end{align}
and
\begin{align}
    H T_0(H) = T_1(H) \ .
\end{align}
This gives the following recurrence for $j=0,\ldots,k$,
\begin{align}
    a^{(k+1)}_j=-r_{k}a_j^{(k)}+\frac {1} 2((1+\delta_{j,1})a_{j-1}^{(k)}+a_{j+1}^{(k)}) \ , 
    \label{eq update a-k}
\end{align}
where $a_{-1}^{(k)}=a_{k+1}^{(k)}=0$.
The new leading coefficient is given separately by
$a^{(k+1)}_{k+1}= a_k^{(k)}/2$ for $k\ge1$.

\end{document}